\documentclass{article}
\usepackage{microtype}
\usepackage{graphicx}
\usepackage{booktabs}
\usepackage{hyperref}

\usepackage[preprint]{icml2027}
\usepackage{amsmath,amssymb,mathtools,amsthm}
\usepackage[capitalize,noabbrev]{cleveref}
\usepackage{algorithm}
\usepackage{algorithmic}
\usepackage{xcolor}

\newif\ifswmrevisions
\swmrevisionstrue

\theoremstyle{plain}
\newtheorem{theorem}{Theorem}[section]
\newtheorem{lemma}[theorem]{Lemma}
\newtheorem{proposition}[theorem]{Proposition}

\theoremstyle{definition}

\theoremstyle{remark}

\newcommand{\E}{\mathbb E}
\newcommand{\R}{\mathbb R}
\newcommand{\OPT}{\mathrm{OPT}}

\newcommand{\Walg}{\mathsf W}
\newcommand{\Palg}{\mathsf P}
\newcommand{\Dalg}{\mathsf D}

\icmltitlerunning{An Improved Algorithm for the Submodular Welfare Problem with Demand Queries}
\icmlkeywords{submodular optimization, welfare maximization, demand oracle, randomized rounding}

\begin{document}
\twocolumn[
\icmltitle{An Improved Algorithm for the Submodular Welfare Problem\\ with Demand Queries}
\begin{icmlauthorlist}
\icmlauthor{Fenghua Wu}{bit}
\icmlauthor{Zhengyang Liu}{bit}
\end{icmlauthorlist}
\icmlaffiliation{bit}{Beijing Institute of Technology, Beijing, China}
\icmlcorrespondingauthor{Zhengyang Liu}{zhengyang@bit.edu.cn}
\vskip 0.3in
]
\printAffiliationsAndNotice{}

\begin{abstract}
We give a randomized polynomial-time algorithm for submodular welfare
maximization with demand queries. For arbitrary normalized monotone
submodular valuations, the algorithm guarantees expected welfare of at
least $0.64443$ times the optimum of the configuration linear program,
improving on the general guarantee of approximately $0.63219$ due to
Feige and Vondr{\'a}k.
The algorithm combines itemwise winner selection with two procedures
that use a second independent draw to augment bids or exchange
complementary parts of the sampled bundles. We weight their welfare bounds so that the gain from augmentation offsets a potential loss from double counting
in the exchange.
\end{abstract}

\section{Introduction}
Let $M$ be a set of $m$ indivisible items, and write
$[n]=\{1,\ldots,n\}$ for the players. Player $i$ has a valuation
$v_i:2^M\to\R_{\ge0}$ with $v_i(\varnothing)=0$. We assume that
$v_i$ is monotone and submodular. The goal is to choose pairwise
disjoint bundles $A_1,\ldots,A_n$ maximizing
\[
 \OPT=\max_{A_1,\ldots,A_n\ \mathrm{disjoint}} \sum_{i\in[n]}v_i(A_i).
\]

Diminishing returns arise in sensor placement and in the
allocation of human supervision for robot data collection~\citep{krause2008sensor,akcin2025fleet}.
Related problems include submodular maximization
under a matroid constraint with group fairness requirements~\citep{elhalabi2024fairness}
and online submodular welfare maximization, where items arrive
sequentially~\citep{udwani2026online}.
Submodular valuations also arise in budget-feasible procurement~\citep{cui2026budget}.
We study the offline allocation problem and ask how well it can be
approximated under different forms of access to the valuations.

\subsection{Related Work}

\paragraph{Value Queries.} \citet{fisher1978analysis} showed that greedy
gives a $1/2$ approximation for monotone submodular maximization under
a matroid constraint. For combinatorial auctions,
\citet{lehmann2001decreasing} obtained a $1/2$ welfare guarantee by
processing items in any order and assigning each item to a player
with the largest marginal gain. This rule uses only value queries,
which return $v_i(S)$ for a specified bundle $S$.
\citet{vondrak2008optimal} raised the ratio to $1-1/e$ using continuous
greedy, an approach later extended to general matroid
constraints~\citep{calinescu2011maximizing}. This ratio is optimal
with polynomially many value queries, since any fixed improvement
requires exponentially many such queries~\citep{mirrokni2008tight}.

\paragraph{Demand Queries and Configuration Rounding.}
A demand query at nonnegative item prices
$p=(p_j)_{j\in M}$ returns a bundle $S$ maximizing
$v_i(S)-\sum_{j\in S}p_j$. Demand queries allow the configuration
linear program (LP) to be solved in polynomial
time (\cref{sec:prelim}).
\citet{dobzinski2006improved} obtained a $1-1/e$ approximation by rounding
the configuration LP.
For fractionally subadditive (XOS) valuations,
\citet{feige2009subadditive} achieved the same factor with a rounding
procedure that uses only the fractional solution.
For submodular valuations, \citet{feige2010submodular} went beyond
$1-1/e$ by combining parts of two independently sampled configurations
per player. Their extended analysis guarantees
$1-1/e+0.00007\approx0.63219$ of the LP value~\citep{feige2009extended}.

Our algorithm improves the polynomial-time
guarantee of Feige and Vondr{\'a}k for general submodular instances from
approximately $0.63219$ to $0.64443$ of the fractional solution's value.
We use valuation information during rounding to construct and augment
supporting bids.

\paragraph{Contention Resolution.}
Contention resolution schemes restore feasibility while controlling
the probability that each selected element survives~\citep{chekuri2014contention}.
In our setting, requests within a bundle may be dependent.
Independence across players lets us analyze contention for each item
separately.

\subsection{Main Result}
We assume that each $v_i(S)$ is rational and
has a known polynomial bound on its encoding length
(\cref{sec:prelim}). Demand queries are exact and use nonnegative
item prices.

\begin{theorem}\label{thm:main}
There is a randomized polynomial-time $0.64443$-approximation
for submodular welfare maximization with demand queries.
\end{theorem}

The guarantee holds relative to the configuration LP.
Given any feasible rational solution of value $L$ and polynomial
support, our rounding algorithm returns a feasible allocation with
expected welfare at least $0.64443L$. An optimal LP solution satisfies
$L\ge\OPT$, which gives the stated approximation ratio.
The analysis gives $(\rho-\varepsilon)L$ for any $\varepsilon>0$,
with $\rho$ as in \eqref{eq:rho} and running time and query complexity
polynomial in $n,m$, the input bit complexity, and $1/\varepsilon$
(\cref{wp:section}).

The algorithm constructs three feasible allocations and returns the one with greatest realized welfare. We lower-bound its expected value by a fixed weighted average of the three procedures. The weights appear in \cref{sec:certificate}.

\subsection{Overview of Techniques}
\citet[Section~3.3]{feige2010submodular} combine
fair rounding with a two-sample butterfly procedure. Fair rounding
gives a better bound when much of the LP value comes from items with
large individual request probabilities. The butterfly branch handles
the remaining case by discarding such items and thinning requests to
control imbalances between the two groups. We seek a bound that works
directly with the original request probabilities.

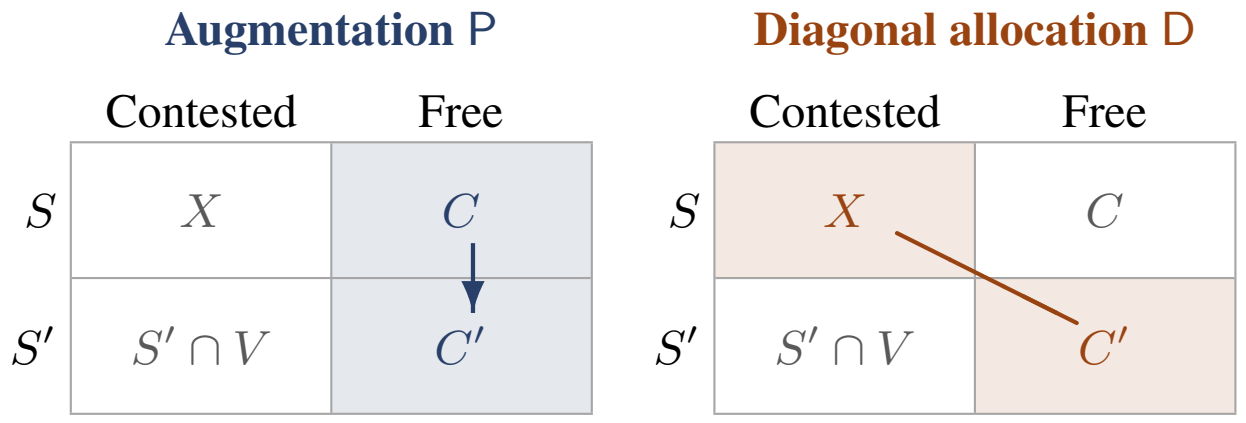
\begin{figure}[t]
\centering
\begingroup
\definecolor{swmAug}{HTML}{283F69}
\definecolor{swmDiag}{HTML}{994311}
\setlength{\unitlength}{0.004\columnwidth}
\footnotesize
\newcommand{\swmPanel}[3]{%
  \put(#1,0){\begin{picture}(120,83)
    \put(15,70){\makebox(104,12){\small\bfseries\color{#2}#3}}
    \put(15,55){\makebox(52,11){Contested}}
    \put(67,55){\makebox(52,11){Free}}
    \put(0,27){\makebox(12,27)[r]{$S$}}
    \put(0,0){\makebox(12,27)[r]{$S'$}}
    \put(67,0){\color{#2!12}\rule{52\unitlength}{27\unitlength}}
    \put(67,0){\makebox(52,27){\color{#2}$C'$}}
    \put(15,0){\makebox(52,27){\color{black!65}$S'\cap V$}}
    \ifnum#1=0\relax
      \put(67,27){\color{#2!12}\rule{52\unitlength}{27\unitlength}}
      \put(67,27){\makebox(52,27){\color{#2}$C$}}
      \put(15,27){\makebox(52,27){\color{black!65}$X$}}
    \else
      \put(15,27){\color{#2!12}\rule{52\unitlength}{27\unitlength}}
      \put(15,27){\makebox(52,27){\color{#2}$X$}}
      \put(67,27){\makebox(52,27){\color{black!65}$C$}}
    \fi
    {\color{black!35}\thinlines%
      \put(15,0){\framebox(104,54){}}
      \put(15,27){\line(1,0){104}}
      \put(67,0){\line(0,1){54}}}
    {\color{#2}\thicklines%
      \ifnum#1=0\relax%
        \put(93,34){\vector(0,-1){14}}
      \else
        \put(49,36){\line(2,-1){36}}
      \fi}
  \end{picture}}}
\begin{picture}(250,83)
  \swmPanel{0}{swmAug}{Augmentation $\Palg$}
  \swmPanel{129}{swmDiag}{Diagonal allocation $\Dalg$}
\end{picture}
\endgroup
\caption{Two uses of the free part $C'$ of the
second sample. On the left, the player retains the bids on $C$.
The arrow points to $C'$, where bids may increase. On the right,
the line connects $X$ and $C'$, whose retained portions are combined
in the diagonal allocation. Shaded cells show the
pieces offered to a player before contention.}
\label{fig:pieces}
\end{figure}

\Cref{fig:pieces} compares the two uses of a second sample.
For a player with valuation $v$ and independent draws $S,S'$,
let $V$ be the union of the other group's requests. These requests split $S$ into
the contested part $X=S\cap V$ and the free part $C=S\setminus V$.
The free part of $S'$ is $C'=S'\setminus V$.

Our main addition is residual augmentation
$\Palg$. Outside the preferred group's reserved requests, each secondary player keeps its bids on $C$ and bids on new items in $C'\setminus C$ at their
successive marginal values starting from $C$. We bound how much
these increments raise the winning bids under competition.

Winner selection $\Walg$ assigns each item to a
highest positive bidder and contributes a stronger bound when
requests are concentrated among a few players. We construct the
initial supporting bids for $\Walg$ and $\Palg$ using private groups
drawn independently of the allocation partition, so both analyses use
the same bid distribution. Diagonal allocation $\Dalg$ follows the
two-sample exchange of the butterfly
procedure~\citep[Algorithm~4]{feige2010submodular}.

The extra value $\gamma=v(C\cup C')-v(C)$
available from the second sample enters the $\Palg$ bound as a gain
and the $\Dalg$ bound as part of the loss from
counting the same value twice. Weighting the two bounds cancels
the expected contribution of $\gamma$. The $\Dalg$
analysis also keeps the signs of the contributions
from gaps between valuations and supporting bids until it averages
over the two player roles.
Together with the contribution of $\Walg$, these estimates give a
bound in terms of the original marginals and explicitly charge the
cost of capping retention probabilities in the analysis.

\section{Preliminaries}\label{sec:prelim}
Let $M$ be the set of $m$ items and $[n]$ the set of players. A configuration is a bundle $S\subseteq M$. Player $i$ values it at $v_i(S)$. Each $v_i:2^M\to\R_{\ge0}$ satisfies $v_i(\varnothing)=0$ and $v_i(S)\le v_i(T)$ for $S\subseteq T$.
Submodularity means that $v_i(S)+v_i(T)\ge v_i(S\cup T)+v_i(S\cap T)$.
For pairwise disjoint $Y_i\subseteq M$, the welfare of $Y$ is $\sum_i v_i(Y_i)$. 

For each pair $(i,S)$, the variable $x_{i,S}$ is the probability of proposing $S$ for
player $i$ before resolving conflicts between players. Write
$x=(x_{i,S})_{i\in[n],\,S\subseteq M}$ for the vector of these
probabilities. The configuration relaxation is

\begin{align}
\max\quad &L(x)=\sum_{i,S}x_{i,S}v_i(S)\label{eq:clp}\\
\text{s.t.}\quad&
 \sum_{i,S:j\in S}x_{i,S}\le1 &&(j\in M),\nonumber\\
&\sum_Sx_{i,S}=1 &&(i\in[n]),\qquad x\ge0,\nonumber
\end{align}
where $L(x)$ is the expected sum of the values of the proposed bundles. The item constraints bound the expected number of requests for each item by one.
The player constraints make each player's weights sum to one.
Any unused probability mass goes to the empty bundle, which
has value zero.

We assume that all $v_i(S)$ are rational with a known polynomial
bound on their encoding length. At nonnegative dual prices $p$,
a demand query for player $i$ returns a bundle maximizing
$v_i(S)-\sum_{j\in S}p_j$. If any dual constraint for player $i$
is violated, this bundle identifies one with the largest violation.
The optimization--separation reduction therefore yields an optimal
solution with only polynomially many positive entries
\citep{groetschel1988geometric,feige2010submodular}.
Demand queries at nonnegative prices also
suffice to recover exact values (\cref{wp:value-from-demand}).

For the rest of the paper, we work with a feasible solution $x$
of value $L=L(x)$. Player $i$ draws $S_i$ from the distribution
$\mathcal D_i$ given by $\mathcal D_i(S)=x_{i,S}$. The marginal request
probability for item $j$ is
$y_{ij}=\Pr[j\in S_i]=\sum_{S\ni j}x_{i,S}$.

To make every item constraint tight, we add a zero-valued dummy
player with request probabilities $d_j=1-\sum_{i\in[n]}y_{ij}$.
A single uniform draw $\xi\in[0,1]$ determines its bundle
$\{j\in M:\xi\le d_j\}$. Each item $j$ is included with probability
$d_j$, and the bundle changes only when $\xi$ crosses one of the
$m$ thresholds. Thus the dummy's distribution has support of size
at most $m+1$.
The dummy leaves $L$ unchanged. From here on, $[n]$ includes the
dummy, so $\sum_{i\in[n]}y_{ij}=1$ for every $j\in M$.
Configuration draws are independent across players and rounds.

\paragraph{Supporting bases.}

A player may win only part of a sampled bundle $S$. To lower-bound
the value of any such part, we assign nonnegative bids to the items
in $S$. For a vector $w$ of bids, $w(T)=\sum_{j\in T}w_j$ denotes
the total bid on $T$.
We use $w|_S$ for the restriction of $w$ to $S$, with zeros outside
$S$ when viewed on $M$. For a valuation $v$, the restriction $v|_S$
has domain $2^S$, the family of subsets of $S$. The polymatroid and
base polytope of this restriction are
\begin{align*}
 P(v|_S)&=\{w\in\R_{\ge0}^{S}:w(T)\le v(T)\ \forall T\subseteq S\},\\
 B(v|_S)&=\{w\in P(v|_S):w(S)=v(S)\}.
\end{align*}
Thus $P(v|_S)$ consists of nonnegative additive lower bounds
on $v$ over subsets of $S$.
A supporting base also matches the value of the full bundle.

An ordering $j_1,\ldots,j_{|S|}$ of $S$ gives a greedy base
by assigning $w_{j_k}=v(S_k)-v(S_{k-1})$, where
$S_0=\varnothing$ and $S_k=\{j_1,\ldots,j_k\}$.
We extend $w$ by zero outside $S$. By monotonicity,
$w(T)=w(T\cap S)\le v(T\cap S)\le v(T)$ for every $T\subseteq M$.
For a linear objective with nonnegative coefficients, ordering the
items by nonincreasing coefficient gives a base that maximizes the
objective over both $P(v|_S)$ and $B(v|_S)$ (\cref{wp:greedy}).

\paragraph{Fair contention.}
A request for an item counts even if its supporting bid is zero.
For a group $\mathcal T\subseteq[n]$ and item $j$, we write
$Q_{\mathcal Tj}$ for the probability of no requests from the group
and $z_{\mathcal Tj}$ for the expected number of requests.
A fair contention rule awards $j$ to exactly one requester whenever
possible. Conditional on requesting $j$, each player retains it with
the same probability $r_{\mathcal Tj}$. Summing over players gives
$r_{\mathcal Tj}z_{\mathcal Tj}=1-Q_{\mathcal Tj}$, the probability
that the rule awards $j$. By independence across players,
\begin{equation}\label{eq:crs-parameters}
 Q_{\mathcal Tj}=\prod_{i\in\mathcal T}(1-y_{ij}),\quad
 z_{\mathcal Tj}=\sum_{i\in\mathcal T}y_{ij},\quad
 r_{\mathcal Tj}=\frac{1-Q_{\mathcal Tj}}{z_{\mathcal Tj}},
\end{equation}
with $r_{\mathcal Tj}=1$ when $z_{\mathcal Tj}=0$.
The polynomial-time rule in \cref{wp:fair-retention} preserves
this probability even after conditioning on the player's entire
sampled bundle containing $j$. For $0<z_{\mathcal Tj}\le1$,
the bound $Q_{\mathcal Tj}\le e^{-z_{\mathcal Tj}}$ and the
concavity of $1-e^{-z}$ on $[0,1]$ give
\begin{equation}\label{eq:crs-floor}
 r_{\mathcal Tj}\ge\frac{1-e^{-z_{\mathcal Tj}}}{z_{\mathcal Tj}}\ge 1-e^{-1}=:a.
\end{equation}

\paragraph{Private supporting bases.}
The order used to construct a supporting base matters because a
higher bid need not raise the winning bid. For player $i$ in a
group $\mathcal T$, we measure competition for item $j$ by
\begin{equation}\label{eq:private-price}
 c_{ij}(\mathcal T)=r_{\mathcal Tj}Q_{\mathcal T\setminus\{i\},j}.
\end{equation}
The factors are the retention probability in a fresh round and the
probability that no rival in $\mathcal T$ requests $j$ in the first
round. In \cref{wp:winner-increment}, their product
determines how much of a bid increment we can count toward the
expected increase in the winning bid.

The allocation partition $\Pi=(A,B)$ assigns each player
independently to the preferred group $A$ or the secondary
group $B$, with equal probabilities. 
Using this partition to order items would make the initial bids
depend on the players' roles. Each draw of $S_i$ therefore has its
own \emph{private group} $A_i$, which contains $i$ and includes
each other player independently with probability $1/2$.
The private groups
$A_i$ are drawn independently across players and draws,
and independently of the configurations and allocation
partitions.

For the private group, we abbreviate $c_{ij}(A_i)$ to $c_{ij}$
and write $c_i=(c_{ij})_{j\in M}$. Player $i$'s greedy base $w_i$
uses the items of $S_i$ in nondecreasing order of $c_{ij}$,
with ties broken by a fixed item order. We extend $w_i$ by zero
outside $S_i$ and call $w_{ij}$ the supporting bid for $j$.

The analysis of residual augmentation (\cref{wp:p-bound}) uses a
reference value $\lambda\ge0$. With $(u)_+=\max\{u,0\}$, the coefficients
$(\lambda-c_{ij})_+$ are nonincreasing along the chosen order.
Hence the same base $w_i$ maximizes
$\sum_{j\in S_i}(\lambda-c_{ij})_+w_j$ over both $P(v_i|_{S_i})$
and $B(v_i|_{S_i})$ for every $\lambda\ge0$.

\section{Three Complementary Allocation Procedures}\label{sec:algorithms}
\Cref{alg:main} rounds the same LP solution in three ways and returns
the allocation of greatest welfare, $\mathsf{val}(X)=\sum_i v_i(X_i)$.
The procedures share the configuration draws, and $\Walg$ and $\Palg$
use the same first-round bids. All three procedures run in polynomial time
(\cref{wp:section}).

\begin{algorithm}[t]
\caption{Demand-oracle welfare maximization}\label{alg:main}
\begin{algorithmic}[1]
\STATE Compute an optimal solution $x$ of \eqref{eq:clp} with
       polynomial support using demand queries (\cref{sec:prelim}).
\STATE Add the dummy player and sample $(A,B)$ as in \cref{sec:prelim}.
\STATE Draw $S_i,S_i'$ from $\mathcal D_i$ for each $i$ and
       construct the private base $w_i$ on $S_i$.
\STATE Obtain $X^{\Walg}$ by winner selection on $(w_i)_i$.
\STATE Obtain $X^{\Palg}$ by running \cref{alg:augmentation}.
\STATE Obtain $X^{\Dalg}$ by running \cref{alg:diagonal}.
\STATE \textbf{return} a candidate maximizing $\mathsf{val}(X)$,
       omitting the dummy's bundle.
\end{algorithmic}
\end{algorithm}

The draws are independent across players and rounds and independent
of the partition $(A,B)$. With $S_i^1=S_i$ and $S_i^2=S_i'$, the
request unions in round $r\in\{1,2\}$ are
\begin{equation}\label{eq:request-unions}
 U_r=\bigcup_{i\in A}S_i^r,\qquad
 V_r=\bigcup_{i\in B}S_i^r.
\end{equation}

\paragraph{Winner selection $\Walg$.}
Each item $j$ goes to a player with the highest positive bid $w_{ij}$.
Ties are broken arbitrarily, and items with no positive bid remain
unassigned.
Since each player's winning bids come from a single supporting base,
$\mathsf{val}(X^{\Walg})\ge\sum_j\max_i w_{ij}$.

\begin{algorithm}[t]
\caption{Residual augmentation $\Palg$}
\label{alg:augmentation}
\begin{algorithmic}[1]
\REQUIRE Partition $(A,B)$, draws $(S_i,S_i')_i$, and bids $(w_i)_i$.
\STATE Set $U\gets\bigcup_{i\in A}S_i$.
\STATE Run winner selection on $U$ within $A$ using $w_i$.
\FOR{each $i\in B$}
  \STATE $C_i\gets S_i\setminus U$, \quad $C_i'\gets S_i'\setminus U$.
  \STATE $F\gets C_i$, \quad $z_i\gets\mathbf 0$.
  \FOR{each $j\in C_i'\setminus C_i$ in a fixed order}
    \STATE $z_{ij}\gets v_i(F\cup\{j\})-v_i(F)$.
    \STATE $F\gets F\cup\{j\}$.
  \ENDFOR
\ENDFOR
\STATE Run winner selection on $M\setminus U$ within $B$
       using $w_i|_{C_i}+z_i$.
\STATE \textbf{return} the combined allocation $X^{\Palg}$.
\end{algorithmic}
\end{algorithm}

\paragraph{Residual augmentation $\Palg$.}
The preferred group reserves all items it requests, even those with
zero bids. On the remaining items, each secondary player keeps its
first-round bids and bids on new items from the second draw at
their successive marginal values.

Even when $w_i(C_i)<v_i(C_i)$, starting from all of $C_i$ lets
the new bids capture the full marginal value of $C_i'$.

\begin{lemma}[Greedy extension]\label[lemma]{lem:greedy-extension}
For every $i\in B$, the increment $z_i$ in \cref{alg:augmentation}
satisfies
\begin{equation*}
 w_i|_{C_i}+z_i\in P(v_i|_{C_i\cup C_i'}),
 \qquad z_i\in P(v_i|_{S_i'}).
\end{equation*}
The total increment equals the marginal value of $C_i'$ given $C_i$,
\begin{equation}\label{eq:replacement-rank}
 z_i(C_i')=v_i(C_i\cup C_i')-v_i(C_i)=:\gamma_i.
\end{equation}
\end{lemma}

\begin{proof}
We suppress the player index. On $C'\setminus C$, the increments
form a greedy base for the normalized monotone submodular function
$f(T)=v(C\cup T)-v(C)$. Their sum telescopes to \eqref{eq:replacement-rank}.
For $E\subseteq C$ and $T\subseteq C'\setminus C$, the greedy base
property (\cref{wp:greedy}) and diminishing returns give
\begin{equation*}
 z(T)\le v(C\cup T)-v(C)\le v(E\cup T)-v(E).
\end{equation*}
Adding $w(E)\le v(E)$ yields $w(E)+z(T)\le v(E\cup T)$.
Every subset of $C\cup C'$ has this form. Taking $E=\varnothing$
gives $z(T)\le v(T)$. Since $z$ vanishes outside $C'\setminus C$,
monotonicity extends this bound to every subset of $S'$.
\end{proof}

Greedy extension obtains the increment $\gamma_i$ needed in
\cref{wp:p-bound} without submodular minimization. The residual
polymatroid in \cref{wp:residual} also permits increases on
$C_i\cap C_i'$.

\begin{algorithm}[t]
\caption{Diagonal allocation $\Dalg$}
\label{alg:diagonal}
\begin{algorithmic}[1]
\REQUIRE Partition $(A,B)$ and draws $(S_i^1,S_i^2)_i$.
\STATE Compute $U_r,V_r$ for $r=1,2$ by \eqref{eq:request-unions}.
\STATE Form the eligible sets $E_{\mathcal T,r}$ in \cref{tab:diagonal}.
\STATE Independently for each group and round, apply fair contention
       to all requests to obtain the retained sets $S_i^{r,*}$.
\FOR{each group $\mathcal T\in\{A,B\}$}
  \FOR{each $i\in\mathcal T$}
    \STATE $X_i^{\Dalg}\gets (S_i^{1,*}\cap E_{\mathcal T,1})
            \cup(S_i^{2,*}\cap E_{\mathcal T,2})$.
  \ENDFOR
\ENDFOR
\STATE \textbf{return} $X^{\Dalg}=(X_i^{\Dalg})_{i\in[n]}$.
\end{algorithmic}
\end{algorithm}

\begin{table}[t]
\caption{Eligible sets $E_{\mathcal T,r}$ for
diagonal allocation, computed before contention.}
\label[table]{tab:diagonal}
\centering
\begin{tabular}{@{}lcc@{}}
\toprule
Group $\mathcal T$ & First draw ($r=1$) & Second draw ($r=2$)\\
\midrule
Preferred $A$ & $V_2$ & $M\setminus V_2$\\
Secondary $B$ & $U_1\setminus(U_2\cup V_2)$ & $M\setminus U_1$\\
\bottomrule
\end{tabular}
\end{table}

\paragraph{Diagonal allocation $\Dalg$.}
In \cref{alg:diagonal}, a secondary player can win an item in $U_1$
if neither group requests it in round two. For each group
$\mathcal T\in\{A,B\}$ and round $r\in\{1,2\}$, the eligible set
$E_{\mathcal T,r}$ depends only on the original requests.
Fair contention determines which player may receive each eligible item.

The preferred group receives $Y=(U_1\cap V_2)\cup(U_2\setminus V_2)$.
The secondary group's first-round awards lie outside $U_2\cup V_2$,
and its second-round awards lie in $V_2\setminus U_1$. Both sets
are disjoint from $Y$. Within each group, the eligible sets for the
two rounds are disjoint, and fair contention selects at most one
winner per item in each round. Thus $X^{\Dalg}$ is feasible.

\section{Welfare Bounds for the Three Procedures}\label{sec:mechanism}

We denote the expected welfares of $\Walg,\Palg,\Dalg$ by $W,P,D$,
respectively. The second draw can raise the winning bids in $\Palg$.
In $\Dalg$, bids from different draws may count the same value twice.
The marginal value of the second draw enters these two welfare bounds
with opposite signs, which allows us to cancel it in \cref{sec:certificate}.

\subsection{Winning Bids Before Augmentation}
Before augmentation, $\Walg$ and $\Palg$ use the same bids but
differ in who can win each item. For an item $j$ and a threshold
$\tau\ge0$, we abbreviate $y_{ij}$ to $y_i$ and write
$u_i=\Pr[w_{ij}>\tau]$. The expected number of bids above $\tau$
is $s=\sum_i u_i$. A positive bid requires a request, so
$0\le u_i\le y_i$ and $s\le\sum_i y_i=1$.

Integrating the tail probability $u_i$ gives $\E[w_{ij}]$.
Since each supporting base sums to the value of its configuration,
\begin{equation*}
 \sum_j\int_0^\infty s\,d\tau
 =\sum_{i,j}\E[w_{ij}]=L.
\end{equation*}
Two further quantities describe repeated requests and differences
between competing bids at the same threshold.

\begin{equation}\label{eq:gh}
\begin{aligned}
 G_\tau &= \sum_i y_i u_i,\\
 H_\tau &= \sum_{i\ne k}u_i(y_k-u_k)
        =s(1-s)-G_\tau+\sum_i u_i^2.
\end{aligned}
\end{equation}
By independence across rounds, $G_\tau$ is the expected number of
players who bid above $\tau$ and request $j$ again. The statistic
$H_\tau$ counts, in expectation, pairs of first-round requesters
with one bid above $\tau$ and the other at or below it.
Integrating over $\tau$ and summing over items gives
$G=\sum_{i,j}y_{ij}\E[w_{ij}]$ and $H$, respectively.
Each pair contributes to $H$ the expected sum of absolute bid
differences over items both players request.

For $y=(y_i)_i$, $u=(u_i)_i$, and $\mathcal H(z)=\prod_i(1-z_i/2)$,
the probabilities that the winning bid exceeds $\tau$ in $\Walg$
and in $\Palg$ before augmentation are
\begin{align*}
 W_\tau &= 1-\prod_i(1-u_i),\\
 P_\tau &= 1-\mathcal H(u)+\mathcal H(y)-\mathcal H(y+u).
\end{align*}

In $\Walg$, the winning bid exceeds $\tau$ whenever any bid does.
In $\Palg$, the probability that at least one preferred player
bids above $\tau$ is $1-\mathcal H(u)$.
A secondary bid can win only if no preferred player requests $j$,
an event of probability $\mathcal H(y)$. For each player $i$, a
preferred request and a secondary bid above $\tau$ are mutually
exclusive, with probabilities $y_i/2$ and $u_i/2$. Independence
across players therefore gives $\mathcal H(y+u)$ for the probability
that neither event occurs for any player.

We measure both probabilities relative to $as$, where $a=1-e^{-1}$
as in \eqref{eq:crs-floor}. The differences $E_{W,\tau}=W_\tau-as$
and $E_{P,\tau}=P_\tau-as$ yield $E_W$ and $E_P$ after integration
and summation over items. The expected sum of winning bids in
$\Walg$ is $aL+E_W$. The supporting bases therefore give
\begin{equation}\label{eq:w-master}
 W\ge aL+E_W.
\end{equation}
The corresponding score for $\Palg$ before augmentation is $aL+E_P$.

\subsection{The Gain from Residual Augmentation}
For a player $i$ with valuation $v=v_i$, the independent draws
$S,S'$ have private supporting bases $w,w'$. As in \cref{fig:pieces},
$V$ denotes the union of one draw from each player in the opposite
group. For a secondary player in $\Palg$, this is the reserved set
$U=U_1$. In $\Dalg$, it is $V_2$ for a preferred player and $U_1$
for a secondary player. Conditional on either role, each other
player joins the opposite group independently with probability
$1/2$. Thus $V$ has the same distribution in all three cases and
is independent of $(S,w)$ and $(S',w')$.

Outside $V$, the second draw adds $\gamma=v(C\cup C')-v(C)$
to the first, where $C=S\setminus V$ and $C'=S'\setminus V$.
The first base is exact on $S$ but can undervalue either $C$ or
$X=S\cap V$. The gaps $h_C=v(C)-w(C)$ and $h_X=v(X)-w(X)$
are nonnegative. We use the following totals over players, with
the player index suppressed inside each expectation.
\begin{equation}\label{eq:gamma}
 \Gamma=\sum_i\E[\gamma],\quad
 H_C=\sum_i\E[h_C],\quad H_X=\sum_i\E[h_X].
\end{equation}

By \cref{lem:greedy-extension}, a secondary player's bids increase
by $\gamma$ in total. An increased bid may still lose, however.
The next lemma bounds the increase in the winning bid for one item.
We suppress $j$ in the retention probability $r_B$ and the absence
probability $Q_{B\setminus\{i\}}$ from \eqref{eq:crs-parameters}.

\begin{lemma}
\label[lemma]{wp:winner-increment}
Let $(X_i,Z_i)$ be independent pairs of nonnegative original bids
and increments across players $i\in B$. Suppose that $X_i>0$
requires a first request of marginal $y_i$ and $Z_i>0$ requires
a second request of marginal $y_i$ whose indicator is independent
of $X_i$. Then
\[
 \E\!\left[\max_{i\in B}(X_i+Z_i)-\max_{i\in B}X_i\right]
 \ge \sum_{i\in B}r_BQ_{B\setminus\{i\}}\E[Z_i].
\]
\end{lemma}

The increment $Z_i$ may depend on both requests. The proof in
\cref{wp:augmentation-proof} uses independence of the second request
from the original bid to bound the probability of crossing each
threshold.

If every coefficient $c_{ij}(B)$ defined in \cref{eq:private-price} were at least $\lambda\ge0$, the weighted
increments of player $i$ would sum to at least $\lambda\gamma_i$.
We bound the shortfall using the private-base fee
\begin{equation*}
 F(\lambda)=\sum_{i,j}\E[(\lambda-c_{ij})_+w_{ij}].
\end{equation*}
Here $c_{ij}$ and $w_{ij}$ use the same private group. A small
$c_{ij}$ moves item $j$ earlier in the greedy order and can increase
its bid. The proof in \cref{wp:fee-proof} accounts for this dependence.

\begin{lemma}
\label[lemma]{wp:fee}
At $\lambda=3/8$, the private-base fee satisfies
$F(3/8)\le G/4+3H/8$.
\end{lemma}

We can use the private-base fee for the actual secondary group because,
conditional on $i\in B$, the law of $B$ is that of $i$'s private group.

\begin{theorem}[Welfare of residual augmentation]
\label{wp:p-bound}
For every $\lambda\ge0$,
\[
 P\ge aL+E_P+\frac{\lambda}{2}\Gamma-\frac12 F(\lambda).
\]
In particular,
\begin{equation}\label{eq:p-master}
 P\ge aL+E_P+\frac{3}{16}\Gamma-\frac18G-\frac{3}{16}H.
\end{equation}
\end{theorem}

\begin{proof}
Conditional on the partition $(A,B)$ and the reserved set $U$,
the pairs of original bids and increments are independent across
secondary players. Outside $U$, a positive increment requires a
second request, independent of the original bid. Summing
\cref{wp:winner-increment} over these items bounds the conditional
gain in winning bids from below by
$\sum_{i\in B}\E[c_i(B)\cdot z_i\mid A,B,U]$, where
$c_i(B)=(c_{ij}(B))_{j\in M}$.

For each $i\in B$, \cref{lem:greedy-extension} gives
$z_i(C_i')=\gamma_i$ and $z_i\in P(v_i|_{S_i'})$. Since $z_i$
is nonnegative and supported on $C_i'$, we have
\begin{align*}
 c_i(B)\cdot z_i
 &=\lambda\gamma_i-\sum_j(\lambda-c_{ij}(B))z_{ij}\\
 &\ge\lambda\gamma_i-\sum_j(\lambda-c_{ij}(B))_+z_{ij}\\
 &\ge\lambda\gamma_i-
   \max_{z\in P(v_i|_{S_i'})}
   \sum_j(\lambda-c_{ij}(B))_+z_j.
\end{align*}
The maximum depends only on $B$ and $S_i'$, so the bound on the
shortfall no longer involves $U$. Conditional on $i\in B$, the pair
$(B,S_i')$ has the law of a private group and an independent draw.
The greedy order in \cref{sec:prelim} attains this maximum for every
$\lambda$. Its conditional expectation is therefore player $i$'s
contribution to $F(\lambda)$.

Under the same conditioning, $U$ has the law of $V$ in
\eqref{eq:gamma}. Thus $\E[\gamma_i\mid i\in B]$ is player $i$'s
contribution to $\Gamma$. Each player belongs to $B$ with probability
$1/2$, giving an expected gain of at least
$(\lambda\Gamma-F(\lambda))/2$. Adding the initial score $aL+E_P$
gives the first bound because the augmented bids support the awarded
bundles. The second follows from \cref{wp:fee} at $\lambda=3/8$.
\end{proof}

\subsection{A Signed Bound for Diagonal Allocation}

We denote the expected score by $D_{\mathrm{mod}}$. To bound the
probability that both rounds contribute items, we cap retention
probabilities at $R\in[a,1]$ in the analysis. The resulting decrease
in expected score is at most $C_R$. With $y_j=(y_{ij})_{i\in[n]}$
and $d_i(y_j)$ as in \cref{diag:setup}, the contributions to
$D_{\mathrm{mod}}$ and $C_R$ at item $j$ and threshold $\tau$ are
\begin{equation}\label{eq:clip-budget}
\begin{aligned}
 D_{\mathrm{mod},\tau}&=\sum_i u_i d_i(y_j),\\
 C_{R,\tau}&=\sum_i u_i\,
      \E_{\Pi\mid i\in A}[(r_{Aj}-R)_+].
\end{aligned}
\end{equation}
The expectation is over the partition $\Pi=(A,B)$ conditional on
$i\in A$, and $r_{Aj}$ is the retention probability in
\eqref{eq:crs-parameters}.

For retained pieces $A_0\subseteq X$ and $T\subseteq C'$, the
signed loss measures how much the modular score exceeds their
joint value,
\begin{equation*}
 \ell(A_0,T)=w(A_0)+w'(T)-v(A_0\cup T).
\end{equation*}
When only one piece survives, the loss is the negative of its
supporting-base gap. We write $h_X(A_0)=v(A_0)-w(A_0)$ and
$h'_{C'}(T)=v(T)-w'(T)$, with $h_X(X)=h_X$.

\begin{lemma}[Pointwise signed loss]
\label[lemma]{diag:signed-loss}
For any $A_0\subseteq X$ and $T\subseteq C'$,
\[
 \ell(A_0,T)\le
 \mathbf1_{\{A_0\ne\varnothing\}}(\gamma+h_C)-h'_{C'}(T).
\]
When $T=\varnothing$, the loss equals $-h_X(A_0)$. Hence the
bound sharpens to
\[
 \begin{aligned}
 \ell(A_0,T)\le{}\,&
 \mathbf1_{\{A_0\ne\varnothing,\ T\ne\varnothing\}}(\gamma+h_C)\\
 &-h'_{C'}(T)-\mathbf1_{\{T=\varnothing\}}h_X(A_0).
 \end{aligned}
\]
\end{lemma}

The proof in \cref{diag:deterministic-subsection} uses submodularity
when both pieces survive. The refined bound is exact whenever either
piece is empty.

\begin{theorem}[Signed diagonal bound]
\label{diag:main}
For every $R\in[a,1]$, let $b=(R^2+R/e)/2$. The expected welfare
of $\Dalg$ satisfies
\begin{equation}\label{eq:signed}
\begin{aligned}
 D\ge\;&D_{\mathrm{mod}}-C_R-\frac{R}{4e}G-b\Gamma\\
       &+(a-b)H_C+\frac a2(1-R)H_X. 
\end{aligned}
\end{equation}
\end{theorem}

\begin{proof}
Capping the retention probabilities and further thinning the first
piece for secondary players only remove items. By monotonicity, a
lower bound on the resulting welfare also holds for $\Dalg$.
After these deletions the expected modular score is at least
$D_{\mathrm{mod}}-C_R-RG/(4e)$ by \cref{diag:averaging-subsection}.

We bound the signed loss conditional on the partition, the player's
draws and bases, and the opposite union $V$. For a preferred player,
the two pieces are conditionally independent. By \cref{diag:lovasz},
replacing each piece by a nested random set with the same marginals
preserves its expected score and can only increase the expected loss.
We use independent uniform thresholds $\xi,\eta\in[0,1]$ for the two
pieces.

Since every clipped retention probability lies in $[a,R]$, both
pieces can be nonempty only on $[0,R]^2$, a region of probability
$R^2$. The second piece equals $C'$ when $\eta\le a$. On the event
$\{\xi\le a,\ \eta>R\}$, of probability $a(1-R)$, the first piece
equals $X$ and the second is empty. By \cref{diag:signed-loss},
the conditional expected loss is at most
\begin{equation*}
 R^2(\gamma+h_C)-a h'_{C'}(C')-a(1-R)h_X .
\end{equation*}

For a secondary player, the second-round requests determine both
whether a first-round item passes the absence test and whether a
second-round item survives. The two pieces can therefore be dependent.
\Cref{diag:secondary-loss-lemma} uses a single uniform threshold for
their union. After thinning, each first-round item survives with
probability at most $R/e$, while each item in $C'$ survives with
probability at least $a$. The conditional expected loss is thus at
most $(R/e)(\gamma+h_C)-a h'_{C'}(C')$.

Conditional on the partition and $V$, the player's two draws and
their bases have the same distribution. Thus $h'_{C'}(C')$ and
$h_C$ have the same conditional expectation. Averaging over the draws
and $V$ and summing over players gives the following bounds for the
preferred and secondary roles, respectively.
\[
 \begin{aligned}
  &R^2\Gamma+(R^2-a)H_C-a(1-R)H_X,\\
  &(R/e)\Gamma+(R/e-a)H_C.
 \end{aligned}
\]
Each role has probability $1/2$. The expected signed loss is
therefore at most $b\Gamma+(b-a)H_C-a(1-R)H_X/2$.
Subtracting it from the lower bound on the modular score gives
\eqref{eq:signed}.
\end{proof}

For the choice of $R$ in \cref{sec:certificate}, the coefficient of
$H_C$ in the loss bound is $R^2-a>0$ for the preferred role and
$R/e-a<0$ for the secondary role. Dropping the negative term before
averaging would leave a loss proportional to $H_C$. Keeping both
terms gives the average coefficient $b-a<0$, so $(a-b)H_C$ adds
to the welfare bound. The joint analysis uses $q=e^{-1/2}$ and
the modular reference value $M_0=1-2q^3+q^4$.

\section{Combining the Welfare Bounds}\label{sec:certificate}
The bounds in \cref{sec:mechanism} measure all three procedures against the same configuration solution. We combine these bounds with fixed weights to derive the approximation guarantee.

\subsection{Canceling the Replacement Terms}

The weights on $P,W,D$ are $1,\kappa,t$, respectively, where
\begin{equation}\label{eq:parameters}
 \kappa=\frac{48}{125},\ R=\frac52(1-e^{-2/5}),\
 t=\frac{3/8}{R^2+R/e}.
\end{equation}
Since $tb=3/16$, the $\Gamma$ terms in \eqref{eq:p-master}
and $t$ times \eqref{eq:signed} cancel. For this $R$, $a\le R<1$
and $b<a$, so the terms involving $H_C$ and $H_X$ are nonnegative.
Omitting them and combining \eqref{eq:w-master}, \eqref{eq:p-master},
and \eqref{eq:signed} gives
\[
 P+\kappa W+tD-[(1+\kappa)a+tM_0]L
 \ge \sum_j\int_0^\infty \mathcal J(u)\,d\tau,
\]
where $\mathcal J(u)$ is the contribution for item $j$ and
threshold $\tau$ defined below.

\subsection{Reduction to Box Vertices}

For each item $j$ and threshold $\tau$, we use the vectors $y,u$
and the sum $s$ from \cref{sec:mechanism}. In terms of $G_\tau$
and $H_\tau$ from \eqref{eq:gh} and $C_{R,\tau}$ from
\eqref{eq:clip-budget}, the contribution at this threshold is
\begin{equation}\label{eq:joint-threshold-target}
\begin{aligned}
\mathcal J(u)={}&E_{P,\tau}+\kappa E_{W,\tau}
  +t(D_{\mathrm{mod},\tau}-M_0s)\\
 &-\left(\frac18+\frac{tR}{4e}\right)G_\tau
   -\frac{3}{16}H_\tau-tC_{R,\tau}.
\end{aligned}
\end{equation}
For fixed $y$, the product formulas for the winning bids are
affine in each $u_i$ separately. The modular and clipping
terms are linear in $u$, and the expression
$H_\tau=\sum_{i\ne k}u_i(y_k-u_k)$ contains no squared terms.
It follows that $\mathcal J$ is affine in each coordinate on
$\prod_i[0,y_i]$. Interpolating one coordinate at a time expresses
every value of $\mathcal J$ as a convex combination of its
vertex values.

It therefore suffices to take $u_i\in\{0,y_i\}$. At such a vertex,
let $I=\{i:u_i=y_i>0\}$. Then $s=\sum_{i\in I}y_i$ and
\[
 G_\tau=\sum_{i\in I}y_i^2,\qquad H_\tau=s(1-s).
\]

\subsection{The Welfare Inequality at a Vertex}

At a vertex, $s$, $G_\tau$, and $H_\tau$ have the forms derived above. The pointwise bound in \cref{cert:owner-pointwise}
and the aggregate bound in \cref{cert:diagonal-aggregate} give
\[
 \begin{aligned}
 D_{\mathrm{mod},\tau}-M_0s
 &\ge \max\{-c_0G_\tau,\ m_0sG_\tau-H_\tau/4\}\\
 &=-c_0G_\tau+
     \bigl((c_0+m_0s)G_\tau-H_\tau/4\bigr)_+,
 \end{aligned}
\]
where $c_0=M_0-q$ and $m_0=\tfrac54q^3-q^4$. The second bound uses
$\sum_i y_i^2\ge G_\tau$ at a vertex.

The winning-bid estimate in \cref{cert:joint-reserve} and the clipping
bound in \cref{cert:mass-clip} give
\[
 \begin{aligned}
 E_{P,\tau}+\kappa E_{W,\tau}
 &\ge H_\tau Q_\kappa(s)
   +[\beta_P(s)+\kappa e^{-s}/2]G_\tau,\\
 C_{R,\tau}&\le (1-R)\bigl[\tfrac98G_\tau+B(s)\bigr].
 \end{aligned}
\]
Here $Q_\kappa$ is the normalized winning-bid term defined in
\cref{cert:reserve-concavity}, $\beta_P$ is the coefficient from
\cref{cert:joint-reserve}, and $B(s)$ is the part of the clipping
bound that depends only on $s$. We use the abbreviations
$T=t(1-R)$, $d(s)=c_0+m_0s$, and $d_1=c_0+m_0$. The coefficient of $G_\tau$ outside the positive
part in the combined bound is
\[
 \begin{aligned}
 \ell(s)={}&\beta_P(s)+\frac{\kappa e^{-s}}2-\frac18\\
 &{}-t\left[c_0+\frac98(1-R)+\frac{R}{4e}\right].
 \end{aligned}
\]
Substituting the three estimates into \eqref{eq:joint-threshold-target}
gives
\[
 \begin{aligned}
 \mathcal J(u)\ge{}&
 H_\tau[Q_\kappa(s)-3/16]-TB(s)\\
 &{}+\ell(s)G_\tau+t(d(s)G_\tau-H_\tau/4)_+.
 \end{aligned}
\]
The sum of the last two terms is piecewise linear in $G_\tau$,
with a breakpoint at $H_\tau/[4d(s)]$ and a nonnegative slope
beyond it. With $\ell_1=\ell(1)$, \cref{cert:covariance-elimination}
gives the lower bound $H_\tau s\ell_1/(4d_1)$ on this sum.

For $0<s<1$, we write $B(s)/H_\tau=1-s/4+\Delta(s)$. The two cases
of the clipping bound in \cref{cert:mass-clip} give
\[
 \Delta(s)=
 \begin{cases}
 \dfrac{s(1-2s)}{8(1-s)},&0<s\le 1/2,\\[2mm]
 \dfrac{(2s-1)(s-1)}{8s},&1/2<s<1.
 \end{cases}
\]
The second expression is nonpositive. In the first case, the substitution $v=1-s$ gives $8\Delta(s)=3-2v-v^{-1}\le 3-2\sqrt2$. Together with the
concavity of $Q_\kappa$ from \cref{cert:reserve-concavity}, this yields
\[
 \frac{\mathcal J(u)}{H_\tau}
 \ge (1-s)A_0+sA_1-\frac{T(3-2\sqrt2)}8,
\]
where
\begin{equation}\label{eq:vertex-endpoints}
\begin{aligned}
 A_0 &= Q_\kappa(0)-\frac3{16}-T,\\
 A_1 &= Q_\kappa(1)-\frac3{16}-\frac{3T}4
                         +\frac{\ell_1}{4d_1}.
\end{aligned}
\end{equation}
Both endpoint values exceed $T(3-2\sqrt2)/8$ by
\cref{cert:rational-check}. At $s=0$, every $u_i$ is zero and
$\mathcal J(u)=0$. At $s=1$, both $H_\tau$ and $B(s)$ vanish,
and the bound before division gives
$\mathcal J(u)\ge(\ell_1+td_1)G_\tau\ge0$. Thus the joint inequality
holds at all vertices and, by affine interpolation, throughout the
box.

\subsection{The Approximation Ratio}

\begin{proposition}[Weighted welfare bound]
\label{prop:certificate}
For the parameters in \eqref{eq:parameters},
\[
 P+\kappa W+tD\ge[(1+\kappa)a+tM_0]L.
\]
\end{proposition}

\begin{proof}
The expression in \eqref{eq:joint-threshold-target} is nonnegative
for every item and threshold. Integrating over thresholds and summing
over items gives the claimed bound.
\end{proof}

\begin{proof}[Proof of \cref{thm:main}]
For each realization, the algorithm returns the allocation of
greatest welfare among the three candidates. Its welfare is at least
the weighted average of the three realized welfares, with weights
$(\kappa,1,t)/(1+\kappa+t)$ in the order $(W,P,D)$.
Taking expectations and applying Proposition~\ref{prop:certificate}
gives an expected welfare of at least $\rho L$, where
\begin{equation}\label{eq:rho}
 \rho=\frac{(1+\kappa)a+tM_0}{1+\kappa+t}
     =a+\frac{t(M_0-a)}{1+\kappa+t}.
\end{equation}
Choosing one procedure at random according to these weights
gives the same guarantee in expectation.

The interval calculation in \cref{cert:rational-check} gives
$\rho>0.644432$. The finite-precision sampling scheme in
\cref{wp:section} reduces expected welfare by at most $\varepsilon L$.
With $\varepsilon=10^{-6}$, the guarantee remains at least $0.64443L$.
For an optimal configuration solution, $L\ge\OPT$.
\end{proof}

\section{Discussion}

With exact demand queries, our randomized polynomial-time algorithm
for submodular welfare maximization achieves expected welfare of at
least $0.64443$ times the optimum of the configuration LP.

The main open problem is to determine the best approximation ratio
achievable with polynomially many demand queries.
\citet[Theorem~1.1]{dobzinski2013communication} show that any fixed
improvement over $1-1/(2e)$ requires exponential communication.
Can we narrow this gap by choosing between residual augmentation
and diagonal allocation item by item while controlling how much
the bids overstate the value of substitute items?

\ificmlshowauthors
\section*{Acknowledgements}
This work is supported by the National Natural Science Foundation of China under Grant No.~62472029.
Fenghua Wu is supported by the National Natural Science Foundation of China under Grant No.~12571095.

\fi

\section*{Impact Statement}
This work improves the approximation guarantee for allocating indivisible resources with diminishing returns. In applications where equitable access matters, total reported utility can be evaluated alongside how resources are distributed across participants. 

\section*{AI Disclosure Statement}
We used ChatGPT to explore research ideas and proof strategies, find relevant literature, and draft parts of the manuscript. We checked the comparisons with prior work against primary sources and verified the numerical bounds using exact rational arithmetic. The authors retain responsibility for the final submission and all its claims.

\bibliography{references}
\bibliographystyle{icml2027}

\clearpage
\appendix
\onecolumn
\section{Configuration LP, Private Bases, and the Algorithms $\Walg$ and $\Palg$}
\label{wp:section}
This appendix gives the complete arguments for winner selection $\Walg$ and residual augmentation $\Palg$. All valuations are normalized, nonnegative, and monotone submodular. Arithmetic is exact over rational numbers of polynomial encoding length. A demand query returns a maximizing set at a nonnegative rational price vector. The usual finite-precision convention is necessary: an oracle that returns only a maximizing set cannot reveal an arbitrary real-valued valuation exactly in finitely many queries.

\subsection{Greedy Bases, Value Recovery, and LP Optimization}

For a normalized monotone submodular function $v$ on a finite ground set $E$, write $P(v)=\{w\in\mathbb R_{\ge0}^{E}:w(T)\le v(T)\text{ for every }T\subseteq E\}$ and $B(v)=\{w\in P(v):w(E)=v(E)\}$. Here and below, $w(T)=\sum_{j\in T}w_j$.

\begin{lemma}[Greedy supporting bases]
\label[lemma]{wp:greedy}
Let $j_1,\ldots,j_q$ order $E$, put $E_\ell=\{j_1,\ldots,j_\ell\}$, and define $w_{j_\ell}=v(E_\ell)-v(E_{\ell-1})$. Then $w\in B(v)$. If $\theta_{j_1}\ge\cdots\ge\theta_{j_q}\ge0$, this $w$ maximizes $\theta\cdot z$ over $P(v)$ and over $B(v)$.
\end{lemma}

\begin{proof}
Monotonicity gives $w\ge0$, and telescoping gives $w(E)=v(E)$. Fix $T\subseteq E$, and let $T_\ell=T\cap E_\ell$ for
$\ell=0,\ldots,q$, where $E_0=\varnothing$.
Thus $T_0=\varnothing$ and $T_q=T$.
If $j_\ell\in T$, then $T_\ell=T_{\ell-1}\cup\{j_\ell\}$.
Since $T_{\ell-1}\subseteq E_{\ell-1}$ and
$j_\ell\notin E_{\ell-1}$, the diminishing-returns property gives
\begin{equation*}
    w_{j_\ell}
 = v(E_{\ell-1}\cup\{j_\ell\})-v(E_{\ell-1})
 \le v(T_{\ell-1}\cup\{j_\ell\})-v(T_{\ell-1})
 = v(T_\ell)-v(T_{\ell-1}). 
\end{equation*}
If $j_\ell\notin T$, then $T_\ell=T_{\ell-1}$, so the
corresponding difference $v(T_\ell)-v(T_{\ell-1})$ is zero.
Summing over the elements of $T$ and inserting these zero differences
gives
\begin{equation*}
 w(T)
 = \sum_{\ell:\,j_\ell\in T} w_{j_\ell}
 \le \sum_{\ell=1}^q \bigl[v(T_\ell)-v(T_{\ell-1})\bigr]
 = v(T_q)-v(T_0) = v(T).
\end{equation*}
For the maximizing assertion, put $\theta_{j_{q+1}}=0$. Every feasible $z$ satisfies 
\begin{equation*}
 \theta\cdot z=\sum_{\ell=1}^q(\theta_{j_\ell}-\theta_{j_{\ell+1}})z(E_\ell)\le\sum_{\ell=1}^q(\theta_{j_\ell}-\theta_{j_{\ell+1}})v(E_\ell)=\theta\cdot w.
\end{equation*}
\end{proof}

\begin{lemma}[Simulating values with nonnegative-price demands]
\label[lemma]{wp:value-from-demand}
Under a polynomial bound on the encoding length of valuation values, a value query can be simulated by polynomially many nonnegative-price demand queries.
\end{lemma}

\begin{proof}
First obtain an upper bound $U\ge v(M)$. Query uniform prices $p=1,2,4,\ldots$ until the returned set is empty. At that point $v(\{j\})\le p$ for every $j$, and submodularity gives $v(M)\le\sum_jv(\{j\})\le mp$; hence $U=mp$ works. The doubling search has polynomial length under the encoding-length assumption. If all values are zero, its first query already suffices.

To recover the marginal $\Delta=v(T\cup\{j\})-v(T)$, give the elements of $T$ price zero, give $j$ price $t\ge0$, and give all other elements price $U+1$. No maximizing set contains an outside element. Monotonicity implies that the best utility among sets containing $j$ is $v(T\cup\{j\})-t$, whereas the best utility among sets omitting $j$ is $v(T)$. Consequently, the returned set contains $j$ whenever $t<\Delta$, and omits $j$ whenever $t>\Delta$. An arbitrary tie-breaking rule at equality does not invalidate binary search with weak endpoint inequalities. Search on $[0,U]$ to polynomially many bits and recover the exact rational marginal. Explicitly, if the denominators of possible marginals are at most $D$, two distinct such rationals differ by at least $D^{-2}$, so an interval of length less than $D^{-2}$ determines the marginal uniquely; continued-fraction rational reconstruction is polynomial. A polynomial bit bound on valuation values gives a polynomial bit bound on $D$. Telescope these marginals along an ordering of the queried set.
\end{proof}

For solving \eqref{eq:clp}, we may relax the player equalities to
inequalities: any missing mass can be put on the empty configuration
at zero value. The dual of this form is
\begin{align}
 \min_{u,p\ge0}\quad & \sum_i u_i+\sum_{j\in M}p_j \nonumber\\
 \text{s.t.}\quad &u_i+p(S)\ge v_i(S)
       &&(i\in[n],\ S\subseteq M),\nonumber
\end{align}
where $u_i$ is the dual variable for player $i$, $p_j$ is the
price of item $j$, and $p(S)=\sum_{j\in S}p_j$. At prices $p\ge0$, a demand query for player $i$ returns a bundle
$S_i$ maximizing $v_i(S)-p(S)$ over all $S\subseteq M$.
By \cref{wp:value-from-demand}, we can evaluate $v_i(S_i)$ exactly.
Thus all constraints for player $i$ hold if and only if
$u_i\ge v_i(S_i)-p(S_i)$.

Under the rational encoding assumption, this separation oracle
allows the ellipsoid method to recover an optimal solution of
\eqref{eq:clp} with polynomial support in polynomial time
\citep{groetschel1988geometric,feige2010submodular}.
A basic optimal solution has at most $n+m$ positive entries,
since \eqref{eq:clp} has $n+m$ constraints apart from nonnegativity.
We add the dummy player only after solving the LP, as described
in \cref{sec:prelim}.

The other standard computational primitive used below is polynomial-time submodular-function minimization from an exact value oracle~\cite{iwata2001combinatorial}. Every invocation is on an explicitly specified submodular function and uses Lemma~\ref{wp:value-from-demand}; no demand oracle for a modified valuation is assumed.

\subsection{Private Groups and Supporting Bids}

For a group $A$ of players and a fixed item, abbreviate its marginals by $y_i$, and put $u_A=\sum_{i\in A}y_i$, $Q_A=\prod_{i\in A}(1-y_i)$, and $r_A=(1-Q_A)/u_A$ when $u_A>0$. Set $r_A=1$ when $u_A=0$. For $i\in A$, define $c_i(A)=r_AQ_{A\setminus\{i\}}$. These definitions are applied separately to every item.

\begin{lemma}[Monotonicity of the coverage ratio]
\label[lemma]{wp:ratio-monotone}
The function $R(x)=(1-\prod_i(1-x_i))/\sum_i x_i$, extended continuously at the origin, is nonincreasing in every coordinate on $[0,1]^q$. In particular, adding players to a group cannot increase $r_A$ or $c_i(A)$ for an existing player $i$.
\end{lemma}

\begin{proof}
For a positive denominator, the sign of the partial derivative in coordinate $i$ is the sign of $\prod_{k\ne i}(1-x_k)(1+\sum_{k\ne i}x_k)-1$. This is nonpositive because $\prod_{k\ne i}(1-x_k)\le\exp(-\sum_{k\ne i}x_k)$ and $(1+t)e^{-t}\le1$ for $t\ge0$. Boundary cases follow by continuity. The second assertion also uses that $Q_{A\setminus\{i\}}$ decreases when players are added.
\end{proof}

Each sampled configuration $S_i$ receives a fresh private random group $A_i$: it contains $i$, and contains every other player independently with probability $1/2$. All private groups are independent across players and sample rounds, and independent of all actual algorithmic partitions and all sampled configurations. Compute the private coefficients $c_{ij}=c_i(A_i)$ and order the items of $S_i$ by nondecreasing $c_{ij}$, breaking ties by a fixed item ordering. Let $w_i$ be the greedy base of $v_i$ restricted to $S_i$, extended by zero outside $S_i$.

By Lemma~\ref{wp:greedy}, the same private base simultaneously maximizes $\sum_j(\lambda-c_{ij})_+z_j$ over $P(v_i|_{S_i})$ for every $\lambda\ge0$. Indeed, ordering $c_{ij}$ increasingly orders $(\lambda-c_{ij})_+$ decreasingly for every $\lambda$. The base and its private coefficients are correlated; no argument below treats them as independent.

\subsection{Algorithm $\Walg$ and its Reserve}

Algorithm $\Walg$ draws one independent configuration and private base per player, and gives each item with a positive bid to a player with maximum bid $w_{ij}$. Ties are broken deterministically. Items with zero maximum bid are left unassigned. Since every player's allocated items are a subset of its supporting configuration, the welfare is at least the sum of winning bids.

For a fixed item $j$, write $y_i=y_{ij}$. At a threshold $\tau\ge0$, set
$a_i=a_{ij}(\tau)=\Pr[w_{ij}>\tau]$ and $s=s_j(\tau)=\sum_i a_i$. 
A bid can exceed $\tau$ only if player $i$ requests item $j$, so
$0\le a_i\le y_i$. The dummy player ensures $\sum_i y_i=1$.
Consequently, $s\le1$ and $\sum_i(y_i-a_i)=1-s$. Define
$G_j(\tau)=\sum_i y_i a_i$ and $H_j(\tau)=s(1-s)-G_j(\tau)+\sum_i a_i^2$.
Summing over all ordered pairs and then removing the terms with $i=k$ gives
\begin{align*}
 \sum_{i\ne k} a_i(y_k-a_k)
 &= \left(\sum_i a_i\right)\left(\sum_k(y_k-a_k)\right)
    -\sum_i a_i(y_i-a_i)\\
 &= s(1-s)-G_j(\tau)+\sum_i a_i^2 = H_j(\tau).
\end{align*}
Each summand on the left is nonnegative because $a_i\ge0$ and $a_k\le y_k$.
Thus $H_j(\tau)\ge0$.

Let $G$ and $H$ be the integrals of $G_j(\tau)$ and $H_j(\tau)$ over
thresholds, summed over items. For each realized nonnegative bid $w_{ij}$,
the set of thresholds $\tau\ge0$ with $\tau<w_{ij}$ has length $w_{ij}$.
Integrating its indicator and taking expectations gives
\begin{equation*}
 \mathbb{E}[w_{ij}]=\int_0^\infty \Pr[w_{ij}>\tau] \, d\tau.
\end{equation*}
The expectation and integral can be exchanged because the indicator is
nonnegative. Since $y_{ij}$ is constant in $\tau$, it follows that
\begin{equation*}
 G=\sum_j\int_0^\infty G_j(\tau)\,d\tau
   =\sum_{i,j}y_{ij}\int_0^\infty a_{ij}(\tau)\,d\tau
   =\sum_{i,j}y_{ij}\mathbb{E}[w_{ij}].
\end{equation*}
Likewise, summing the integrated threshold probabilities over all players
and items gives
\begin{equation*}
 \sum_j\int_0^\infty s_j(\tau)\,d\tau
 =\sum_{i,j}\mathbb{E}[w_{ij}]
 =\sum_i\mathbb{E}[v_i(S_i)]=L.
\end{equation*}
The second equality uses $\sum_{j\in M}w_{ij}=v_i(S_i)$ for every draw,
since $w_i$ is a base on $S_i$ and is zero outside it. The last equality
is the definition of the configuration-LP objective $L$.

Set $a=1-e^{-1}$, $\beta=1/(2e)$, and $\delta=1-2/e$. Define the exact modular reserve $E_W=\sum_j\int_0^\infty[1-\prod_i(1-a_{ij}(\tau))-a s_j(\tau)]\,d\tau$.

\begin{lemma}[Winner reserve]
\label[lemma]{wp:w-reserve}
The expected welfare of $W$ is at least $aL+E_W$, and $E_W\ge\beta G+\delta H$.
\end{lemma}

\begin{proof}
Fix an item $j$ and a threshold $\tau\ge0$, and write
$a_i=\Pr[w_{ij}>\tau]$. The maximum bid is at most $\tau$ precisely
when every player's bid is at most $\tau$. By independence across
players, $\Pr[\max_i w_{ij}>\tau]=1-\prod_i(1-a_i)$.
Integrating over $\tau$ and summing over items gives the expected sum
of winning bids. By the definition of $E_W$ and the identity
$\sum_j\int_0^\infty s_j(\tau)\,d\tau=L$, this sum is $aL+E_W$.
Every winning bundle is supported by its winner's private base, so
the expected welfare is at least this sum.

We next establish the product estimate
$\prod_i(1-x_i)\le e^{-u}(1-g/2)$ for nonnegative $x_i$ with
$u=\sum_i x_i\le1$ and $g=\sum_i x_i^2$. Since $x_i\le1$ for each $i$,
we have $0\le g\le u\le1$. If some $x_i=1$, the product is zero and
the upper bound is nonnegative. Otherwise, the logarithmic series gives
\begin{equation*}
 -\sum_i\log(1-x_i)-u
 = \sum_i\sum_{k=2}^{\infty}\frac{x_i^k}{k}
 \ge \frac g2+\frac13\sum_i x_i^3
 \ge \frac g2+\frac{g^2}{3}.
\end{equation*}
The last step follows by applying Cauchy--Schwarz to the vectors with
coordinates $\sqrt{x_i}$ and $x_i^{3/2}$. This gives
$g^2\le u\sum_i x_i^3\le\sum_i x_i^3$.
For the comparison term, use $1/k\le1/2$ for every $k\ge2$ to obtain
\begin{equation*}
 -\log(1-g/2)
 = \frac g2+\sum_{k=2}^{\infty}\frac{(g/2)^k}{k}
 \le \frac g2+\frac{g^2}{8(1-g/2)}
 \le \frac g2+\frac{g^2}{4}.
\end{equation*}
Thus $-\sum_i\log(1-x_i)-u\ge-\log(1-g/2)$.
Rearranging and exponentiating yields the product estimate.

To bound $E_W$, fix $j$ and $\tau$, and abbreviate $G_j(\tau)$ and
$H_j(\tau)$ by $G_j$ and $H_j$. For fixed request marginals $y$, let
$J(a_1,\ldots,a_n)=1-\prod_i(1-a_i)-as-\beta G_j-\delta H_j$.
We show that $J\ge0$ on the box $\prod_i[0,y_i]$.
The product is affine in each $a_i$ when the other coordinates are fixed.
The quantities $s$ and $G_j$ are linear, and the expression
$H_j=\sum_{i\ne k}a_i(y_k-a_k)$ is affine in each coordinate because
each term uses distinct indices. Thus $J$ is affine in each coordinate
separately. For each $i$ with $y_i>0$, interpolate between $a_i=0$ and
$a_i=y_i$ with weights $1-a_i/y_i$ and $a_i/y_i$, respectively.
Coordinates with $y_i=0$ are already fixed at zero. Repeating this
interpolation over the coordinates expresses $J$ as a convex combination
of its values at the vertices. It therefore suffices to check those vertices.

At a vertex, let $I=\{i:a_i=y_i>0\}$. Then $s=\sum_{i\in I}y_i$
and $G_j=\sum_{i\in I}y_i^2=\sum_i a_i^2$, so $H_j=s(1-s)$.
Applying the product estimate to $(y_i)_{i\in I}$ gives
\begin{align*}
 1-\prod_i(1-a_i)-as
 &= 1-\prod_{i\in I}(1-y_i)-as\\
 &\ge 1-e^{-s}(1-G_j/2)-as\\
 &= h(s)+\frac{e^{-s}}2G_j,
\end{align*}
where $h(s)=1-e^{-s}-as$. Since $s\le1$, the coefficient of $G_j$
is at least $\beta=1/(2e)$.

To bound $h(s)$, evaluate the following integral for $0<s<1$:
\begin{align*}
 \int_0^1\int_0^{1-u}e^{-(su+v)}\,dv\,du
 &= \int_0^1 e^{-su}\bigl(1-e^{-(1-u)}\bigr)\,du\\
 &= \frac{1-e^{-s}}{s}-\frac{e^{-s}-e^{-1}}{1-s}\\
 &= \frac{1-e^{-s}-(1-e^{-1})s}{s(1-s)}
  = \frac{h(s)}{s(1-s)}.
\end{align*}
Because $u\ge0$ and $s\le1$, the integrand is at least $e^{-(u+v)}$.
Integrating this lower bound over the same region gives
$\int_0^1(e^{-u}-e^{-1})\,du=1-2/e=\delta$.
Hence $h(s)\ge\delta s(1-s)$ for $0<s<1$. At $s=0$ and $s=1$,
both sides are zero, so the bound holds on the entire interval.

Combining the two bounds gives $J\ge0$ at every vertex, and interpolation
gives $J\ge0$ throughout the box. Integrating the resulting threshold
inequality and summing over items yields $E_W\ge\beta G+\delta H$.
\end{proof}

\subsection{The Residual Polymatroid}

\begin{lemma}[Residual feasibility and rank]
\label[lemma]{wp:residual}
Let $S,S'$ be two configurations, let $w$ be a supporting base on $S$, and let $U$ be any set. Put $C=S\setminus U$, $C'=S'\setminus U$, and $D=C\cup C'$. Define $f(T)=v(T)-w(T\cap C)$ for $T\subseteq D$, and $g(B)=\min_{B\subseteq T\subseteq D}f(T)$. Then $g$ is normalized, nonnegative, monotone, and submodular. The nonnegative vectors $z$ supported on $C'$ satisfying $w|_C+z\in P(v|_D)$ are exactly $P(g|_{C'})$. Moreover, $g(C')\ge v(C\cup C')-v(C)$, and every such $z$ belongs to $P(v|_{S'})$ after extension by zero.
\end{lemma}

\begin{proof}
The function $f$ is submodular because it is a submodular function minus a modular one. Also $f(T)\ge0$, since $w(T\cap C)\le v(T\cap C)\le v(T)$. Thus $g\ge0$ and $g(\emptyset)=0$. Monotonicity follows from minimization over a smaller family of supersets. For $B_1,B_2$, choose minimizing supersets $T_1,T_2$. Submodularity of $f$ yields $g(B_1)+g(B_2)=f(T_1)+f(T_2)\ge f(T_1\cup T_2)+f(T_1\cap T_2)\ge g(B_1\cup B_2)+g(B_1\cap B_2)$.

For a nonnegative vector $z$, the constraints $z(T)\le f(T)$ for all $T$ are equivalent to $z(B)\le g(B)$ for all $B$. In one direction, if $T\supseteq B$, then $z(B)\le z(T)\le f(T)$; minimize over $T$. In the other direction use $g(T)\le f(T)$. Restricting $z$ to $C'$ gives exactly $P(g|_{C'})$, because $z(T)=z(T\cap C')\le g(T\cap C')\le g(T)$.

For any $T\supseteq C'$, submodularity gives $v(T)+v(C)\ge v(C\cup C')+v(T\cap C)$. Since $w(T\cap C)\le v(T\cap C)$, it follows that $f(T)\ge v(C\cup C')-v(C)$. Minimize to obtain the rank bound. Finally, feasibility of $w|_C+z$ and nonnegativity of $w|_C$ give $z(R)\le v(R)$ for every $R\subseteq C'$. Monotonicity extends these inequalities to every subset of $S'$.
\end{proof}

The rank $g(B)$ is evaluated by minimizing the submodular function $T\mapsto v(T)-w(T\cap C)$ subject to $B\subseteq T\subseteq D$, equivalently by unconstrained submodular minimization on $D\setminus B$. Hence a nonnegative linear objective on this residual polymatroid is optimized by Lemma~\ref{wp:greedy}, using at most $|C'|$ such minimizations. This supplies the needed implementation of the residual step.

\subsection{Proof of \cref{wp:winner-increment}}
\label{wp:augmentation-proof}
In \cref{wp:winner-increment}, the original bids and nonnegative increments
$(X_i,Z_i)$ are independent across players. Positive bids and increments
require first- and second-round requests, respectively, each with marginal
probability $y_i$. The second-round request is independent of $X_i$.
Under these conditions, the lemma gives
\begin{equation*}
 \mathbb{E}\!\left[\max_{i\in B}(X_i+Z_i)-\max_{i\in B}X_i\right]
 \ge \sum_{i\in B}r_BQ_{B\setminus\{i\}}\mathbb{E}[Z_i].
\end{equation*}

\begin{proof}
At threshold $\tau\ge0$, let $a_i=\Pr[X_i>\tau]$ and
$b_i=\Pr[X_i\le\tau<X_i+Z_i]$. The request conditions give $a_i\le y_i$
and $b_i\le y_i(1-a_i)$, since the event counted by $b_i$ requires a
second-round request independent of $X_i$.

Suppose first that all $a_i<1$, and set $q_i=b_i/(1-a_i)\le y_i$.
By independence across players, the probabilities that no bid exceeds
$\tau$ before and after augmentation are $\prod_i(1-a_i)$ and
$\prod_i(1-a_i-b_i)$, respectively. Their difference $\Delta(\tau)$ is the
increase in the probability that the winning bid exceeds $\tau$.
By coverage-ratio monotonicity (\cref{wp:ratio-monotone}),
\begin{equation*}
 \Delta(\tau)
 =\prod_i(1-a_i)\left[1-\prod_i(1-q_i)\right]
 \ge r_B\sum_i b_i\prod_{k\ne i}(1-a_k)
 \ge \sum_i r_BQ_{B\setminus\{i\}}b_i,
\end{equation*}
where the last step uses $a_k\le y_k$. If some $a_i=1$, then $b_i=0$ and
$y_i=1$, so all terms on the right vanish. The original maximum already
exceeds $\tau$ almost surely, so $\Delta(\tau)=0$ in this case.

Let $M=\max_i X_i$ and $M^+=\max_i(X_i+Z_i)$, with both maxima over $B$.
Then $\Delta(\tau)=\Pr[M\le\tau<M^+]$. For each realization, the intervals
$[M,M^+)$ and $[X_i,X_i+Z_i)$ have lengths $M^+-M$ and $Z_i$, respectively.
Integrating their indicators over $\tau$ and taking expectations turns the
threshold bound into the claimed inequality.
\end{proof}

\subsection{Bounding the private-base fee}
\label{wp:fee-proof}

At $\lambda=3/8$, the private-base fee satisfies $F(3/8)\le G/4+3H/8$ (\cref{wp:fee}).

\begin{proof}
Fix an item $j$ and a threshold $\tau\ge0$. Suppress the item index in
$y_i$, $w_i$, and $c_i$, and recall that $\sum_i y_i=1$.
Write $a_i=\Pr[w_i>\tau]$ and $s=\sum_i a_i$. With $\lambda=3/8$, set
\begin{equation*}
 F_\tau=\sum_i\mathbb E\!\left[(\lambda-c_i)_+
             \mathbf 1_{\{w_i>\tau\}}\right],
 \qquad T=\lambda H_\tau+G_\tau/4.
\end{equation*}
We will show that $F_\tau\le T$ for every $j$ and $\tau$.
Here $G_\tau=\sum_i y_i a_i$ and
$H_\tau=s(1-s)-G_\tau+\sum_i a_i^2$, as in \eqref{eq:gh}.
We first bound the fee for a fixed private group, then average over
private groups before comparing the resulting bounds with $T$.

\paragraph{A pointwise coefficient estimate.}
Fix an owner of mass $x$, let $t$ be the mass of the other players in its
private group, and let $Q$ be the product of their absence probabilities.
Thus $x+t\le1$, $1-t\le Q\le e^{-t}$, and
$c=Q[1-(1-x)Q]/(x+t)$. Put $z=t+x/2$.
We claim $(3/8-c)_+\le(z-5/8)_+$.
Equivalently, it suffices to show that
$c\ge\min\{3/8,1-z\}$.

For fixed $x,t$, the expression for $c$ is concave in $Q$, so it is
enough to bound both endpoints of the interval for $Q$.
At $Q=1-t$, if $t\ge1/2$, then
\begin{equation*}
 c-(1-z)=\frac{x(x-t+2t^2)}{2(x+t)}
        =\frac{x[x+t(2t-1)]}{2(x+t)}\ge0.
\end{equation*}
If $t\le1/2$, the endpoint expression $c=(1-t)(x+t-xt)/(x+t)$
decreases in $x$. Its minimum under $x+t\le1$ is $(1-t)(1-t+t^2)$,
which decreases on $[0,1/2]$ and is at least $3/8$.

At $Q=e^{-t}$, draw $U$ uniformly from $[0,1]$ and set
$Y=\min\{t+(t+x)U,2t\}$. Integrating over $U$ gives
\begin{equation*}
 \mathbb E[e^{-Y}]
 =\frac{\int_t^{2t}e^{-y}\,dy+x e^{-2t}}{t+x}
 =\frac{e^{-t}-(1-x)e^{-2t}}{t+x}=c.
\end{equation*}
Since $z(1+U)-[t+(t+x)U]=x(1-U)/2\ge0$, we have $Y\le z(1+U)$.
The exponential $e^{-y}$ decreases in $y$, so
\begin{equation*}
 c\ge\mathbb E[e^{-z(1+U)}]
   =\int_1^2 e^{-zu}\,du
   =\frac{e^{-z}-e^{-2z}}{z}=:f(z).
\end{equation*}
The function $f$ is decreasing. If $q=e^{-5/8}$, then
$3/8\le q\le5/8$.
The lower bound follows from $e^u\le(1-u)^{-1}$ for $0\le u<1$,
and the upper bound follows from $e^{5/8}\ge1+5/8>8/5$.
Hence $q(1-q)\ge15/64$ and $f(5/8)\ge3/8$.
This gives $f(z)\ge3/8$ for $z\le5/8$.
For $z\ge5/8$, the function $B(z)=e^{-z}-e^{-2z}-z+z^2$ is
nondecreasing, since
\begin{equation*}
 B'(z)=2z-1+2(e^{-z}-1/4)^2-1/8
       \ge 2z-9/8\ge1/8.
\end{equation*}
As $B(5/8)\ge0$, we have $f(z)\ge1-z$.
Together these estimates prove $c\ge\min\{3/8,1-z\}$, and hence
the claimed positive-part inequality.
Degenerate zero-denominator cases follow by continuity.

\paragraph{A global moment bound that preserves correlation.}
For the private group of player $i$, write
$Z_i=y_i/2+\sum_{k\ne i}y_kB_k$, where the $B_k$ are independent
fair bits. The random variable $X_i=Z_i-1/2$ is symmetric about zero
and has variance $\mathbb E X_i^2=\frac14\sum_{k\ne i}y_k^2$.
For any symmetric $X$ and $d>0$, the pointwise inequality
$(t-d)_+\le t^2/(4d)$ gives
\begin{equation*}
 \mathbb E(X-d)_+=\tfrac12\mathbb E(|X|-d)_+
                 \le\frac{\mathbb E X^2}{8d}.
\end{equation*}
Since $Z_i-5/8=X_i-1/8$, the pointwise coefficient estimate and
the choice $d=1/8$ yield
\begin{equation*}
 \mu_i:=\mathbb E(3/8-c_i)_+
 \le\mathbb E(X_i-1/8)_+
 \le\mathbb E X_i^2=\tfrac14\sum_{k\ne i}y_k^2.
\end{equation*}

Although the event $w_i>\tau$ can depend on the private group, it
implies $j\in S_i$. The event $j\in S_i$ is independent of the private
group. Replacing the bid event by this request event therefore gives
\begin{equation*}
 F_\tau\le\sum_i\mathbb E\!\left[(\lambda-c_i)_+
              \mathbf 1_{\{j\in S_i\}}\right]
        =\sum_i y_i\mu_i
        \le\tfrac14\sum_i y_i\sum_{k\ne i}y_k^2.
\end{equation*}
Put $Y=\sum_i y_i^2$. Since $\sum_i y_i=1$, Cauchy--Schwarz gives
$Y^2\le(\sum_i y_i)(\sum_i y_i^3)=\sum_i y_i^3$. Hence
\begin{equation*}
 F_\tau\le M:=\tfrac14\left(Y-\sum_i y_i^3\right)
             \le\tfrac14Y(1-Y).
\end{equation*}

\paragraph{Verifying the threshold inequality.}
The bound $M$ depends only on $y$, whereas $T$
also depends on the bid probabilities $a_i$. We first show that $T\ge M$
when $s$ is large. For smaller $s$, we also use bounds that depend on
the $a_i$.

Suppose first that $s\ge1/2$.
Set $V=G_\tau+H_\tau=s(1-s)+\sum_i a_i^2$.
Then $V\ge s(1-s)$ and $V\ge sY$.
For the second inequality, when $0<s<1$, write $y=sp+(1-s)q$ for the
probability vectors $p_i=a_i/s$ and $q_i=(y_i-a_i)/(1-s)$.
Convexity of the squared Euclidean norm and $\sum_i q_i^2\le1$ give
\begin{equation*}
 Y\le s\sum_i p_i^2+(1-s)\sum_i q_i^2
   \le\frac{\sum_i a_i^2}{s}+1-s=\frac{V}{s}.
\end{equation*}
At $s=1$, we have $a_i=y_i$ for every $i$, so $V=Y$.
If $Y\ge1-s$, then $sY\ge Y(1-Y)$. Otherwise $Y<1-s\le1/2$,
and monotonicity of $u(1-u)$ on $[0,1/2]$ gives $s(1-s)\ge Y(1-Y)$.
In either case, $T=V/4+H_\tau/8\ge V/4\ge M\ge F_\tau$.

Now suppose $s<1/2$ and some player $d$ has marginal $h=y_d\ge1/2$.
Lemma~\ref{wp:ratio-monotone} permits lower-bounding any owner's
coefficient by its coefficient when every player belongs to the group.
For the dominant owner the latter is $Q[1-(1-h)Q]$, where $Q\ge h$.
This expression increases in $Q$ because $h\ge1/2$, and is at least
$h(1-h+h^2)\ge3/8$. Thus the dominant owner's fee is zero.

For another owner, if the dominant player is absent from its private
group, the group's total mass is at most $1-h\le1/2$, and the pointwise
coefficient estimate gives zero fee.
If the dominant player is present, the full-group absence product
excluding the current owner satisfies $h(1-h)\le Q\le1-h\le1/2$.
Indeed, the dominant player contributes the factor $1-h$, and the
remaining factors have product at least $1-(1-h)=h$. Thus
\begin{equation*}
 c_i\ge Q(1-Q)\ge h(1-h)(1-h+h^2)\ge(3/8)(1-h).
\end{equation*}
It follows that $(\lambda-c_i)_+\le\lambda h$ for every $i\ne d$.
Writing $s_o=\sum_{i\ne d}a_i$, we obtain $F_\tau\le\lambda h s_o$.

Fix all $a_i$ with $i\ne d$ and regard $T$ as a function of $a_d$.
The expansion $H_\tau=\sum_{i\ne k}a_i(y_k-a_k)$ shows that $T$ is
affine in $a_d$. At $a_d=0$, the terms with $k=d$ give
$H_\tau\ge h s_o$, so $T(0)\ge\lambda h s_o$. At $a_d=h$, the total
is $s_o+h\ge1/2$, and the preceding case gives $T(h)\ge M$.
Both endpoint values therefore exceed or equal the same upper bound
$\min\{\lambda h s_o,M\}$ on $F_\tau$. Affine interpolation gives
$T(a_d)\ge\min\{\lambda h s_o,M\}\ge F_\tau$ throughout $[0,h]$.

It remains to consider $s<1/2$ with every
$y_i<1/2$. We first show that $c_i\ge3/16$ for every player.
By group monotonicity it suffices to consider the full group.
For a fixed player $i$, put $Q=\prod_{k\ne i}(1-y_k)$.
Concavity of $\log(1-x)$ on $[0,1/2]$ gives the chord bound
$\log(1-x)\ge-2x\log 2$. Summing over $k\ne i$ yields
\begin{equation*}
 Q\ge 2^{-2(1-y_i)}\ge1/4,
 \qquad Q\le e^{-(1-y_i)}\le e^{-1/2}<3/4.
\end{equation*}
Thus $c_i\ge Q(1-Q)\ge3/16$, which implies $F_\tau\le(3/16)s$.

If $s\le1/4$, then $G_\tau\le s/2$, and hence
\begin{equation*}
 \frac{T}{\lambda}
 =s(1-s)+\sum_i a_i^2-\frac{G_\tau}{3}
 \ge s(1-s)-\frac{s}{6}\ge\frac{7s}{12}\ge\frac{s}{2}.
\end{equation*}
Thus $T\ge(3/16)s\ge F_\tau$.

If $1/4<s<1/2$, completing the square gives
$\sum_i a_i^2-G_\tau/3=\sum_i(a_i-y_i/6)^2-Y/36\ge-Y/36$.
Since $Y\le(\max_i y_i)\sum_i y_i\le1/2$, we obtain
\begin{equation*}
 \frac{T-M}{\lambda}
 \ge s(1-s)-\frac{Y}{36}-\frac23Y(1-Y)
 \ge\frac{3}{16}-\frac{13}{72}=\frac1{144}>0.
\end{equation*}
Here $s(1-s)\ge3/16$, and $Y/36+(2/3)Y(1-Y)$ increases on $[0,1/2]$.
Thus $T\ge M\ge F_\tau$ in the last case.

For each realized bid, $\int_0^\infty\mathbf 1_{\{w_i>\tau\}}\,d\tau=w_i$.
Integrating $F_\tau\le T$ and summing over items therefore gives
\begin{equation*}
 F(3/8)=\sum_j\int_0^\infty F_\tau\,d\tau
 \le\sum_j\int_0^\infty T\,d\tau
 =\tfrac14G+\tfrac38H.
\end{equation*}
\end{proof}

\subsection{An Explicit Fair Contention Rule}
\label{wp:fair-crs}

Diagonal allocation $\Dalg$ uses the fair contention rule of
\citet{feige2010submodular}. Fix an item and a group of players.
Within the group, players request the item independently, with
probabilities $y_i$. Let $u=\sum_i y_i$ and let $T$ be the set of
requesters. If $T=\varnothing$, leave the item unassigned.
Otherwise, $u>0$, and the rule proceeds in three steps.

\begin{enumerate}
 \item Draw a player $K$ from the entire group, independently of the
       requests, with $\Pr[K=k]=y_k/u$.

 \item If $T\setminus\{K\}$ is nonempty, set $T'=T\setminus\{K\}$.
       Otherwise, set $T'=T$.

 \item Choose a player uniformly from $T'$ and assign the item to
       that player.
\end{enumerate}

The rule runs in polynomial time and selects exactly one requester
whenever $T$ is nonempty.

\begin{lemma}[Exact fair retention]
\label[lemma]{wp:fair-retention}
Conditional on requesting the item, each player receives it with
probability $r=(1-\prod_k(1-y_k))/u$. The same probability applies
conditional on any full configuration of that player that contains
the item and has positive probability.
\end{lemma}

\begin{proof}
First fix the request set $T$ and a player $i\in T$. If $T=\{i\}$,
then $i$ wins with probability one. If $|T|\ge2$, the probability
that $i$ wins is
\begin{equation*}
 \pi_i(T)=\frac{1}{u}\left(
   \frac{\sum_{k\in T\setminus\{i\}}y_k}{|T|-1}
   +\frac{\sum_{k\notin T}y_k}{|T|}
 \right).
\end{equation*}
The first term accounts for removing another requester, leaving
$|T|-1$ eligible players. The second accounts for drawing a player
outside $T$, leaving all $|T|$ requesters eligible. Drawing $K=i$
eliminates $i$ whenever $|T|\ge2$.

Now condition only on $i\in T$. For $k\ne i$, let $N_{-i,-k}$
count the requesters other than $i$ and $k$, and write
$Q_{-i}=\prod_{k\ne i}(1-y_k)$. Given $K=k\ne i$, the eligible
players are $i$ and these $N_{-i,-k}$ other requesters, regardless
of whether $k$ requested the item. Given $K=i$, player $i$ wins
only when all other players are absent. Averaging over $K$ gives
\begin{equation*}
 u\,\Pr[i\text{ wins}\mid i\in T]
 =\sum_{k\ne i}y_k\,\mathbb E\!\left[\frac{1}{N_{-i,-k}+1}\right]
  +y_iQ_{-i}.
\end{equation*}

To evaluate the sum, consider choosing uniformly from
$T\setminus\{i\}$ whenever this set is nonempty. For each $k\ne i$,
the probability of choosing $k$ is the corresponding summand.
Indeed, $k$ requests with probability $y_k$, independently of
$N_{-i,-k}$, and then has selection probability $1/(N_{-i,-k}+1)$.
Summing over $k\ne i$ gives the probability $1-Q_{-i}$ that at
least one other player requests the item. Hence
\begin{equation*}
 u\,\Pr[i\text{ wins}\mid i\in T]
 =1-Q_{-i}+y_iQ_{-i}
 =1-(1-y_i)Q_{-i}
 =1-\prod_k(1-y_k).
\end{equation*}
Dividing by $u$ gives $r$. Conditioning further on player $i$'s
full configuration preserves the distribution of the other players'
requests and the rule's independent random choices, so the same
calculation applies.
\end{proof}

All configuration draws, private groups, group partitions, greedy
computations, and residual minimizations in $\Walg$ and $\Palg$ have
polynomial description and query complexity. The same holds for the
fair contention rule. To obtain a fixed polynomial running-time bound
for sampling, compute $U=\sum_i v_i(M)$ using
Lemma~\ref{wp:value-from-demand}. Every feasible allocation has
welfare in $[0,U]$. The case $L=0$ is immediate, so assume $L>0$.

Let $N$ be a polynomial upper bound on the number of nonuniform
discrete draws, and let $q_{\max}$ bound their support sizes.
Implement each draw by comparing a uniform $b$-bit grid point with
the exact rational cumulative probabilities. The total variation
distance from the intended distribution is at most $q_{\max}2^{-b}$.
Choose $b$ so that $Nq_{\max}2^{-b}\le\varepsilon L/U$, for example
\begin{equation*}
 b=\left\lceil\log_2\!\left(
      \frac{Nq_{\max}U}{\varepsilon L}
    \right)\right\rceil+1.
\end{equation*}
The rational encoding bounds make this a polynomial bit count.
Couple each approximate draw with its intended conditional
distribution as long as the two runs agree. By a union bound, the
probability that the runs ever differ is at most $\varepsilon L/U$.
Their expected welfares therefore differ by at most $\varepsilon L$,
giving the guarantee $(\rho-\varepsilon)L$ in fixed polynomial time.
Since $U$ bounds the welfare of every feasible allocation, the same
argument applies to any specified feasible configuration solution
of value $L$.

\section{A Signed Bound for Diagonal Allocation}
\label{diag:sec}

We first establish feasibility and account for the cost of capping retention probabilities. We then bound the signed loss for each player role and average the two bounds to obtain the welfare guarantee for $\Dalg$.

\subsection{Rounding Rule and Notation}
\label{diag:setup}

As in \cref{sec:prelim}, each player $i$ has a normalized monotone
submodular valuation $v_i$ and a configuration distribution $\mathcal D_i$.
Write $y_{ij}=\Pr_{S\sim\mathcal D_i}[j\in S]$ and
$y_j=(y_{ij})_{i\in[n]}$. With the dummy player included,
$\sum_i y_{ij}=1$ for every item $j$.
Each draw $S$ comes with a nonnegative supporting vector $w$ that
vanishes outside $S$ and satisfies $w(T)\le v_i(T)$ for all
$T\subseteq S$, with equality at $T=S$.
The pairs $(S,w)$ are independent across players and rounds and
independent of the allocation partition. For a given player, $w$ may
depend on $S$ and on private randomness.
Let $\mu_{ij}=\mathbb E[w_{ij}]$, so that
$G=\sum_{i,j}y_{ij}\mu_{ij}$, and recall that $a=1-e^{-1}$.

\paragraph{Fair contention and clipping.}

Write $\Pi=(\mathcal A,\mathcal B)$ for the partition into preferred
and secondary players, denoted by $(A,B)$ in \cref{sec:algorithms}.
Each player independently joins $\mathcal A$ with probability $1/2$
and $\mathcal B$ otherwise.
For each player $i$, draw two independent pairs $(S_i^r,w_i^r)$,
one for each round $r\in\{1,2\}$. For a group $\mathcal T$ and item $j$,
recall from \eqref{eq:crs-parameters} that
\begin{equation*}
 z_{\mathcal Tj}=\sum_{k\in\mathcal T}y_{kj},\qquad
 Q_{\mathcal Tj}=\prod_{k\in\mathcal T}(1-y_{kj}),\qquad
 r_{\mathcal Tj}=
 \begin{cases}
 (1-Q_{\mathcal Tj})/z_{\mathcal Tj},&z_{\mathcal Tj}>0,\\
 1,&z_{\mathcal Tj}=0.
 \end{cases}
\end{equation*}
Apply the fair contention rule of \cref{wp:fair-crs} within each group
and round, and let $S_i^{r,*}$ be the resulting set of items won by $i$.
By \cref{wp:fair-retention}, conditional on the partition and on any
realization of $S_i^r$ containing $j$, a player $i\in\mathcal T$ retains
$j$ with probability $r_{\mathcal Tj}$. The rule uses fresh randomness
across groups and rounds. Retention events for different items within
a round may be correlated.

For the analysis, we cap the retention probabilities at $R\in[a,1]$.
This cap limits the range of thresholds for which a retained piece
can be nonempty in the nested-set coupling of
\cref{diag:lovasz-subsection}. Set
$\bar r_{\mathcal Tj}=\min\{r_{\mathcal Tj},R\}$.
Independently keep each $j\in S_i^{r,*}$ with probability
$\bar r_{\mathcal Tj}/r_{\mathcal Tj}$, and denote the resulting set
by $\bar S_i^r$. By \eqref{eq:crs-floor}, the conditional retention
probability after clipping satisfies $a\le\bar r_{\mathcal Tj}\le R$.

\paragraph{Request masks and feasibility.}

All masks are computed from the original requests. For $r\in\{1,2\}$, let
\begin{equation*}
 U_r=\bigcup_{i\in\mathcal A}S_i^r,\qquad
 V_r=\bigcup_{i\in\mathcal B}S_i^r,\qquad
 Y=(U_1\cap V_2)\cup(U_2\setminus V_2).
\end{equation*}
The clipped allocation gives player $i$ the bundle
\begin{equation}
 \bar D_i=
 \begin{cases}
 (\bar S_i^1\cap V_2)\cup(\bar S_i^2\setminus V_2),
     &i\in\mathcal A,\\[2mm]
 \bigl[(\bar S_i^1\cap U_1)\cup(\bar S_i^2\setminus U_1)\bigr]\setminus Y,
     &i\in\mathcal B.
 \end{cases}
 \label{diag:allocation}
\end{equation}
Within each group, fair contention makes the retained sets disjoint
in each round, and the two rounds use complementary masks.
Every preferred bundle lies in $Y$, which is removed from every
secondary bundle. Thus the allocation is feasible even when clipping
leaves some items of $Y$ unassigned.

Let $X_i^{\Dalg}$ be the bundle assigned by \cref{alg:diagonal}.
Using the same requests and contention outcomes in both allocations
gives $\bar D_i\subseteq X_i^{\Dalg}$ because clipping only deletes
items and all masks are fixed. Let $\widehat D_i$ be the bundle after
the additional thinning of the secondary first-round piece in
\cref{diag:secondary-subsection}, with $\widehat D_i=\bar D_i$ for
$i\in\mathcal A$. Write $D$, $\bar D$, and $\widehat D$ for the expected
welfares of the actual, clipped, and further thinned allocations,
respectively. The inclusions $\widehat D_i\subseteq\bar D_i
\subseteq X_i^{\Dalg}$ and monotonicity give
\begin{equation*}
 D=\sum_i\mathbb E[v_i(X_i^{\Dalg})]
 \ge \sum_i\mathbb E[v_i(\bar D_i)]=\bar D
 \ge \sum_i\mathbb E[v_i(\widehat D_i)]=\widehat D.
\end{equation*}

\paragraph{Modular welfare, replacement value, and bid gaps.}

The modular score assigns each allocated item the supporting bid from
the round that supplied it. Let $D_{\mathrm{mod}}$ be the expected
score before clipping and put $Q_j=\prod_k(1-y_{kj})$.
Averaging over the two roles of player $i$ gives the coefficient
$d_i(y_j)$ of $\mu_{ij}$. As derived in \cref{diag:averaging-subsection},
\begin{equation*}
 d_i(y_j)=\frac12\,
 \mathbb E_{\Pi\mid i\in\mathcal A}
 \left[r_{\mathcal A j}
 \bigl\{1+Q_j+(1-Q_j)Q_{\mathcal B j}\bigr\}\right],
 \qquad D_{\mathrm{mod}}=\sum_{i,j}\mu_{ij}d_i(y_j).
\end{equation*}
Clipping replaces $r_{\mathcal A j}$ by $\bar r_{\mathcal A j}$.
Since the expression in braces is at most two, the resulting decrease
in expected modular score is at most
\begin{equation*}
 C_R=\sum_{i,j}\mu_{ij}\,
 \mathbb E_{\Pi\mid i\in\mathcal A}
 \!\left[(r_{\mathcal A j}-R)_+\right].
\end{equation*}
Both expectations over $\Pi$ use the actual allocation partition,
which is independent of the draws that determine the supporting bids.

To compare the modular score with the value of the combined bundle,
fix a player $i$ and write $(S,w)=(S_i^1,w_i^1)$ and
$(S',w')=(S_i^2,w_i^2)$. Let $V=V_2$ if $i\in\mathcal A$ and
$V=U_1$ if $i\in\mathcal B$. Conditional on either role, each other
player independently belongs to the opposite group with probability
$1/2$ and contributes one configuration when selected. Thus $V$ is
independent of the two draws of $i$ and has the law used in
\eqref{eq:gamma}.

Write $X=S\cap V$, $C=S\setminus V$, and $C'=S'\setminus V$.
The replacement value $\gamma$ measures the gain from adding $C'$ to
$C$, while $h_C$ and $h_X$ measure the gaps between the valuation and
the first-round supporting bids on $C$ and $X$. In the notation of
\eqref{eq:gamma},
\begin{align*}
 \gamma&=v_i(C\cup C')-v_i(C),&
 h_C&=v_i(C)-w(C),&
 h_X&=v_i(X)-w(X),\\
 \Gamma&=\sum_i\mathbb E[\gamma],&
 H_C&=\sum_i\mathbb E[h_C],&
 H_X&=\sum_i\mathbb E[h_X].
\end{align*}
Monotonicity gives $\gamma\ge0$, and the supporting inequalities give
$h_C,h_X\ge0$.

The proof of \cref{diag:main} uses the pointwise signed-loss bound in
\cref{diag:deterministic-subsection} and the nested-set coupling in
\cref{diag:lovasz-subsection} to control the expected loss.
\Cref{diag:secondary-subsection} handles the dependence between the
secondary gate and second-round retention.
\Cref{diag:averaging-subsection} bounds the expected modular score
after both thinning steps.

\subsection{Pointwise Signed Loss}
\label{diag:deterministic-subsection}

Fix a player $i$, its two draws $(S,w),(S',w')$, and the opposite
union $V$. Write $v=v_i$ and use $X,C,C'$ from \cref{diag:setup}.
For retained pieces $A_0\subseteq X$ and $T\subseteq C'$, the signed
loss is $\ell(A_0,T)=w(A_0)+w'(T)-v(A_0\cup T)$.
\Cref{diag:signed-loss} bounds this loss in terms of the replacement
value and the bid gaps, retaining the full gap on the surviving piece
when the other is empty.

\begin{proof}[Proof of \Cref{diag:signed-loss}]
Since $A_0\subseteq S\cap V$ and $C=S\setminus V$, the sets $A_0$
and $C$ are disjoint subsets of $S$. Thus
$w(A_0)+w(C)=w(A_0\cup C)\le v(A_0\cup C)$.
Moreover, $(A_0\cup T)\cap(C\cup T)=T$. Submodularity followed by
monotonicity gives
\begin{equation*}
 v(A_0\cup T)+v(C\cup T)
 \ge v(A_0\cup C\cup T)+v(T)
 \ge v(A_0\cup C)+v(T).
\end{equation*}
Combining these inequalities and using $T\subseteq C'$, we obtain
\begin{align*}
 \ell(A_0,T)
 &\le v(A_0\cup C)-w(C)+w'(T)-v(A_0\cup T)\\
 &\le v(C\cup T)-w(C)-h'_{C'}(T)\\
 &\le v(C\cup C')-w(C)-h'_{C'}(T)\\
 &=\gamma+h_C-h'_{C'}(T),
\end{align*}
where $h'_{C'}(T)=v(T)-w'(T)$ and the last equality follows by
adding and subtracting $v(C)$.

If $A_0=\varnothing$, the loss is exactly $-h'_{C'}(T)$, so the term
$\gamma+h_C$ is needed only when $A_0\ne\varnothing$. This proves
the first bound. If $T=\varnothing$, then $h'_{C'}(T)=0$ and
$\ell(A_0,T)=-h_X(A_0)$, where $h_X(A_0)=v(A_0)-w(A_0)$.
Using this identity restricts the positive term to the case where
both pieces are nonempty and gives the refined bound.
\end{proof}

\subsection{Nested-set Coupling}
\label{diag:lovasz-subsection}

\begin{lemma}[Nested sets minimize expected submodular value]
\label[lemma]{diag:lovasz}
Let $f$ be a submodular function on a finite ground set and let $Z$
be a random subset with marginals $p_j=\Pr[j\in Z]$. For a uniform
threshold $t\in[0,1]$, set $Z(t)=\{j:p_j\ge t\}$. Then
\begin{equation*}
 \mathbb E[f(Z)]\ge\int_0^1 f(Z(t))\,dt.
\end{equation*}
For any modular function $m$, replacing $Z$ by $Z(t)$ can therefore
only increase the expected signed loss $m(Z)-f(Z)$.
\end{lemma}

\begin{proof}
Order the elements by nonincreasing $p_j$, breaking ties arbitrarily.
Let $P_j$ be the prefix ending at $j$, and put
$d_j=f(P_j)-f(P_j\setminus\{j\})$.
For each $j\in T$, diminishing returns bounds $d_j$ by the marginal
gain of $j$ when only the preceding elements of $T$ are present.
Summing over $j\in T$ gives $d(T)\le f(T)-f(\varnothing)$.
This part of the greedy argument in \cref{wp:greedy} applies even
when some $d_j$ are negative and $f(\varnothing)\ne0$.

Every $Z(t)$ is a prefix of the chosen order, so telescoping gives
$d(Z(t))=f(Z(t))-f(\varnothing)$. Since
$\Pr[j\in Z(t)]=p_j$, we obtain
\begin{align*}
 \mathbb E[f(Z)]-f(\varnothing)
 \ge \mathbb E[d(Z)]=\sum_j p_jd_j
 =\int_0^1\sum_j d_j\mathbf 1_{\{t\le p_j\}}\,dt
 =\int_0^1\bigl[f(Z(t))-f(\varnothing)\bigr]\,dt.
\end{align*}
Adding $f(\varnothing)$ proves the first claim. The two random sets
have the same marginals and hence the same expected modular score,
which proves the signed-loss bound.
\end{proof}

For a preferred player, the two pieces are conditionally independent
given the partition, the player's draws, and the opposite union.
We can therefore fix one piece and apply \cref{diag:lovasz} to the
other, using independent thresholds in the two applications.
For a secondary player, both pieces depend on the second-round requests.
We apply the lemma once to their union in \cref{diag:secondary-subsection}.

\subsection{The Secondary Gate}
\label{diag:secondary-subsection}

For a secondary player $i\in\mathcal B$, a first-round item survives
the preferred mask only if no player requests it in the second round.
We call this absence test the \emph{secondary gate}. The same
second-round requests also determine which items compete for the
second piece, so the two pieces can be dependent.

On $U_1$, membership in $Y$ is equivalent to membership in
$U_2\cup V_2=\bigcup_k S_k^2$. Outside $U_1$, every item of
$\bar S_i^2$ lies in $V_2$ and hence outside $Y$. Thus
\eqref{diag:allocation} reduces to
\begin{equation*}
 \bar D_i=
 \left[(\bar S_i^1\cap U_1)\setminus\bigcup_k S_k^2\right]
 \cup(\bar S_i^2\setminus U_1).
\end{equation*}

Write $S'=S_i^2$ and $q_{-i,j}=\prod_{k\ne i}(1-y_{kj})$.
Conditional on $S'$, the gate blocks every $j\in S'$ and passes each
$j\notin S'$ with probability $q_{-i,j}$. Although
$Q_j=(1-y_{ij})q_{-i,j}\le e^{-1}$, the conditional probability
$q_{-i,j}$ can exceed $e^{-1}$. To cap it in the analysis, independently
keep each surviving first-round item $j$ with probability
\begin{equation*}
 \theta_{ij}=
 \begin{cases}
 \min\{1,e^{-1}/q_{-i,j}\},&q_{-i,j}>0,\\
 1,&q_{-i,j}=0.
 \end{cases}
\end{equation*}
Together with the second piece $\bar S_i^2\setminus U_1$, these
retained items form $\widehat D_i$.

\begin{lemma}[Cost of capping the secondary gate]
\label[lemma]{diag:gate-fee}
The additional thinning reduces the expected modular score by at most
$RG/(4e)$ in total over secondary players.
\end{lemma}

\begin{proof}
Fix an item $j$ and a partition $\Pi$ with $i\in\mathcal B$.
Conditional on $S_i^1$ and its supporting vector, each requested
item $j$ survives first-round contention and clipping with probability
$\bar r_{\mathcal B j}$ by \cref{wp:fair-retention} and the independence
of the private randomness. Since $w_{ij}^1=0$ outside $S_i^1$, the
expected retained bid is $\mu_{ij}\bar r_{\mathcal B j}$.
Independently, $j$ belongs to $U_1$ with probability
$1-Q_{\mathcal A j}$.

In the second round, $i$ omits $j$ with probability $1-y_{ij}$.
Given this omission, the probability that $j$ passes the gate and is
then removed by the extra thinning is
\begin{equation*}
 q_{-i,j}(1-\theta_{ij})
 =q_{-i,j}-\min\{q_{-i,j},e^{-1}\}
 =(q_{-i,j}-e^{-1})_+.
\end{equation*}
By independence across rounds, the expected score removed for this
pair $(i,j)$, conditional on $\Pi$, is
\begin{equation*}
 \mu_{ij}\bar r_{\mathcal B j}(1-Q_{\mathcal A j})
 (1-y_{ij})(q_{-i,j}-e^{-1})_+.
\end{equation*}
Since $\sum_k y_{kj}=1$, we have $Q_j\le e^{-1}$ and hence
\begin{equation*}
 (1-y_{ij})(q_{-i,j}-e^{-1})_+
 =\bigl[Q_j-(1-y_{ij})e^{-1}\bigr]_+\le y_{ij}/e.
\end{equation*}
Conditional on $i\in\mathcal B$, each other player joins
$\mathcal A$ independently with probability $1/2$. Thus
\begin{equation*}
 \mathbb E_{\Pi\mid i\in\mathcal B}[1-Q_{\mathcal A j}]
 =1-\prod_{k\ne i}(1-y_{kj}/2)
 \le\tfrac12\sum_{k\ne i}y_{kj}\le\tfrac12.
\end{equation*}
Using $\bar r_{\mathcal B j}\le R$ and $\Pr[i\in\mathcal B]=1/2$,
the unconditional cost for $(i,j)$ is at most $R\mu_{ij}y_{ij}/(4e)$.
Summing over players and items gives $RG/(4e)$.
\end{proof}

\begin{lemma}[Secondary signed loss after capping the gate]
\label[lemma]{diag:secondary-loss-lemma}
For $i\in\mathcal B$, condition on the partition, the two draws
$(S,w),(S',w')$ of $i$, and $V=U_1$. Let $A_0\subseteq X$ and
$T\subseteq C'$ be the first and second pieces of $\widehat D_i$.
Under this conditioning,
\begin{equation*}
 \mathbb E[\ell(A_0,T)]
 \le \frac R e(\gamma+h_C)-a\,h'_{C'}(C').
\end{equation*}
\end{lemma}

\begin{proof}
All probabilities and expectations below are conditional on the
data in the lemma. For $j\in X$, first-round retention is independent
of the second-round gate and the extra thinning coin. Hence
\begin{equation*}
 \Pr[j\in A_0]
 =\bar r_{\mathcal B j}\mathbf 1_{\{j\notin S'\}}
   \min\{q_{-i,j},e^{-1}\}\le R/e.
\end{equation*}
For $j\in C'$, the second piece has marginal
$\Pr[j\in T]=\bar r_{\mathcal B j}\ge a$.

Since $X\cap C'=\varnothing$, the two bids define a single modular
function $m(Z)=w(Z\cap X)+w'(Z\cap C')$ on $X\cup C'$.
In particular, $\ell(A_0,T)=m(A_0\cup T)-v_i(A_0\cup T)$.
Apply \cref{diag:lovasz} to $A_0\cup T$ using one uniform threshold
$t$ for all items. Write $A_0(t)$ and $T(t)$ for the intersections
of the resulting nested set with $X$ and $C'$, respectively.
The marginal bounds imply that $A_0(t)=\varnothing$ for $t>R/e$
and $T(t)=C'$ for $t\le a$.

By the first inequality in \cref{diag:signed-loss} and the
nonnegativity of $h'_{C'}$ on all subsets of $C'$, we obtain
\begin{align*}
 \mathbb E[\ell(A_0,T)]
 &\le\int_0^1\ell(A_0(t),T(t))\,dt\\
 &\le\int_0^1\left[
   \mathbf 1_{\{t\le R/e\}}(\gamma+h_C)
   -\mathbf 1_{\{t\le a\}}h'_{C'}(C')\right]dt\\
 &=\frac R e(\gamma+h_C)-a\,h'_{C'}(C').
\end{align*}
\end{proof}

\subsection{Modular Score after Thinning}
\label{diag:averaging-subsection}

Let $\bar D_{\mathrm{mod}}$ and $\widehat D_{\mathrm{mod}}$ denote
the expected modular scores after clipping and after the additional
thinning, respectively. To compute $\bar D_{\mathrm{mod}}$, fix the
partition $\Pi$ and consider the contribution of player $i$ and item $j$.

For $i\in\mathcal A$, the first round supplies $j$ on $V_2$ and the
second round supplies it on the complement of $V_2$. This mask is
independent of the preferred group's draws and contention outcomes.
The two contributions therefore sum to
\begin{equation*}
 \mu_{ij}\bar r_{\mathcal A j}(1-Q_{\mathcal B j})
 +\mu_{ij}\bar r_{\mathcal A j}Q_{\mathcal B j}
 =\mu_{ij}\bar r_{\mathcal A j}.
\end{equation*}

For $i\in\mathcal B$, the first piece requires $j\in U_1$ and the
absence of all second-round requests for $j$. Here we average over
$S_i^2$ as well, so the gate passes with probability
$Q_j=(1-y_{ij})q_{-i,j}$. The second piece requires $j\notin U_1$.
By the allocation identity in \cref{diag:secondary-subsection},
the two contributions sum to
\begin{equation*}
 \mu_{ij}\bar r_{\mathcal B j}(1-Q_{\mathcal A j})Q_j
 +\mu_{ij}\bar r_{\mathcal B j}Q_{\mathcal A j}
 =\mu_{ij}\bar r_{\mathcal B j}
   \bigl[Q_{\mathcal A j}+(1-Q_{\mathcal A j})Q_j\bigr].
\end{equation*}

Each role has probability $1/2$. Swapping the group names in the
secondary contribution puts both expectations under the law of
$\Pi$ conditional on $i\in\mathcal A$. The combined coefficient of
$\mu_{ij}$ inside this expectation is
\begin{equation*}
 \frac{\bar r_{\mathcal A j}}2
 \bigl[1+Q_{\mathcal B j}+(1-Q_{\mathcal B j})Q_j\bigr]
 =\frac{\bar r_{\mathcal A j}}2
 \bigl[1+Q_j+(1-Q_j)Q_{\mathcal B j}\bigr].
\end{equation*}
Using $r_{\mathcal A j}$ in place of $\bar r_{\mathcal A j}$ gives
the coefficient before clipping in \cref{diag:setup}. Since
$r_{\mathcal A j}-\bar r_{\mathcal A j}=(r_{\mathcal A j}-R)_+$
and the bracket is at most two,
\begin{equation*}
 D_{\mathrm{mod}}-\bar D_{\mathrm{mod}}
 =\sum_{i,j}\frac{\mu_{ij}}2\,
 \mathbb E_{\Pi\mid i\in\mathcal A}
 \left[(r_{\mathcal A j}-R)_+
       \bigl\{1+Q_j+(1-Q_j)Q_{\mathcal B j}\bigr\}\right]
 \le C_R.
\end{equation*}
Applying \cref{diag:gate-fee} now gives
\begin{equation*}
 \widehat D_{\mathrm{mod}}
 \ge\bar D_{\mathrm{mod}}-\frac{R}{4e}G
 \ge D_{\mathrm{mod}}-C_R-\frac{R}{4e}G.
\end{equation*}

The difference $\widehat D_{\mathrm{mod}}-\widehat D$ is the total
expected signed loss. Averaging the preferred and secondary loss
bounds as in the proof of \cref{diag:main} bounds this difference
by $b\Gamma+(b-a)H_C-a(1-R)H_X/2$, where $b=(R^2+R/e)/2$.
Subtracting this upper bound from the modular score yields
\begin{equation*}
 D\ge\widehat D
 \ge D_{\mathrm{mod}}-C_R-\frac{R}{4e}G-b\Gamma
      +(a-b)H_C+\frac a2(1-R)H_X,
\end{equation*}
which is \eqref{eq:signed}.

\section{Proof of the Approximation Ratio}
\label{cert:appendix}

We combine the fee bound for $\Palg$ from \cref{wp:fee} and the signed welfare bound for $\Dalg$ from \cref{diag:main} with the winning-bid bounds. We derive the required modular and clipping estimates, reduce the joint inequality to its vertices, and verify the endpoint margins that yield the approximation ratio.

Write $q=e^{-1/2}$, $a=1-q^2$, $\beta=q^2/2$,
$\delta=1-2q^2$, $M_0=1-2q^3+q^4$, $c_0=M_0-q$, and
$m_0=5q^3/4-q^4$.

For a fixed item, the request probabilities $y_i$ sum to one after
we add the dummy player. At threshold $\tau>0$, let $a_i$ denote
the probability that player $i$ bids above $\tau$ (denoted by $u_i$
in \cref{sec:mechanism}). Then $0\le a_i\le y_i$. We abbreviate
$G_\tau,H_\tau$ to $G,H$ in the pointwise calculations. With
$s=\sum_i a_i$ and $G=\sum_i y_i a_i$, \eqref{eq:gh} gives
\begin{equation*}
 H=s(1-s)-G+\sum_i a_i^2
  =\sum_{i<j}\bigl[a_i(y_j-a_j)+a_j(y_i-a_i)\bigr]\ge0.
\end{equation*}
When we sum over items and integrate over thresholds, $G$ and $H$
denote the corresponding totals, and the total for $s$ is the LP value $L$.

We write $\mathcal P(z)=\prod_i(1-z_i)$ for $z\in[0,1]^n$ and
$\mathcal H(z)=\prod_i(1-z_i/2)$ for $z\in[0,2]^n$.

\subsection{A Pointwise Modular Bound}
\label{cert:owner-section}

For a group $A$, put $u_A=\sum_{i\in A}y_i$, $Q_A=\prod_{i\in A}(1-y_i)$, and $r_A=(1-Q_A)/u_A$ for $u_A>0$, with $r_A=1$ at $u_A=0$. Let $Q=\prod_i(1-y_i)$. Assign players independently and uniformly to groups $A$ and $B$. The coefficient $d_i(y)$ measures the modular contribution of player $i$ in $\Dalg$ before clipping. By the definition in \cref{diag:setup}, $d_i(y)=\tfrac12\mathbb E[r_A(1+Q+(1-Q)Q_B)\mid i\in A]$.

\begin{lemma}[Balanced scalar bound]
\label[lemma]{cert:owner-scalar}
For $0\le x\le1/2$, let $q_x=e^{-(1-x)/2}$ and define $g(x)$ by
\begin{equation*}
 (1+x)g(x)=1+xq_x-(2-3x+x^2)q_x^3+(1-2x+x^2)q_x^4.
\end{equation*}
Then $g(x)\ge M_0-c_0x$.
\end{lemma}

\begin{proof}
We first verify that $3/5<q<5/8$. The first three terms of the
exponential series give $e^{1/2}>1+1/2+1/8=13/8>8/5$.
Starting with the quadratic term, the ratio of successive terms
is at most $1/6$, so $e^{1/2}\le1+1/2+(1/8)/(1-1/6)=33/20<5/3$.
The function $1-z-2z^3+z^4$ decreases on $[0,1]$ because its
derivative is $-1-2z^2(3-2z)<0$. Thus
$c_0\ge1-5/8-2(5/8)^3+(5/8)^4=161/4096>0$.

Let $F(x)=(1+x)[g(x)-M_0+c_0x]$. Differentiation using
$q_x'=q_x/2$ gives $F(0)=F'(0)=0$ and
\begin{equation*}
 F''(x)=\left(1+\frac{x}{4}\right)q_x
 +\left(\frac52+\frac{3x}{4}-\frac{9x^2}{4}\right)q_x^3
 +(4x^2-2)q_x^4+2c_0.
\end{equation*}
On $[0,1/2]$, the first term is at least $q$, the coefficient of
$q_x^3$ is at least $2$, and $q_x^3\ge q^3$. Moreover,
$q_x^4\le q^2$, so $(4x^2-2)q_x^4\ge-2q^2$. Consequently,
$F''(x)\ge q+2q^3-2q^2+2c_0=q[(1-q)^2+q^2]+2c_0>0$.
Integrating twice from zero gives $F(x)\ge0$, as claimed.
\end{proof}

\begin{lemma}[Pointwise owner bound]
\label[lemma]{cert:owner-pointwise}
For every marginal vector $y$ of total mass one and every owner $i$, $d_i(y)\ge M_0-c_0y_i$.
\end{lemma}

\begin{proof}
Write $x=y_i$ and $z=1-x$. We first treat $0\le x\le1/2$. Fix a partition of the other players into two groups. Let their masses be $s,t$ and their absence products be $u,v$, respectively. Thus $s+t=z$, $1-s\le u\le e^{-s}$, and $1-t\le v\le e^{-t}$. Put $A=x+s$ and $B=x+t$, so $A+B=1+x$, $u\ge B$, and $v\ge A$.

Each partition and its reversal have the same probability.
Their two conditional owner coefficients have average $d_{\mathrm{pair}}$
given by
\begin{equation*}
 4d_{\mathrm{pair}}
 =\frac{1-zu}{A}\bigl[1+v+zuv(1-v)\bigr]
 +\frac{1-zv}{B}\bigl[1+u+zuv(1-u)\bigr].
\end{equation*}
In the first term, $(1-zu)/A$ is the retention probability when the
owner joins the group of mass $s$, and $Q=zuv$ and $Q_B=v$.
Reversing the groups gives the second term. The factor $4$ accounts
for the factor $1/2$ in $d_i$ and the averaging over the two partitions.

\paragraph{Absence probabilities.}
Let $C=4d_{\mathrm{pair}}$. Holding $A,B,v,x$ fixed gives
$\partial C/\partial u=-D/(AB)$, where
\begin{equation*}
 D=zB\bigl[1+v^2+2zuv(1-v)\bigr]
   -A(1-zv)\bigl[1+zv(1-2u)\bigr].
\end{equation*}
We show that $D\ge0$ throughout the feasible domain. Both bracketed
expressions are nonnegative since $1+zv(1-2u)\ge1-zv\ge0$.
With $B=1+x-A$, the expression $D$ is nonincreasing in $A$.
Since $A\le v$, it suffices to bound $D$ at $A=v$.

At $A=v$, the expression factors as
\begin{equation*}
 D=(1-zv)F+x(1-v)z\bigl[1+v^2+2uvz(1-v)\bigr],
 \qquad F=z-v+2zuv(z+xv).
\end{equation*}
The coefficient of $u$ in $F$ is nonnegative. Since $u\ge B=1+x-v$
at $A=v$, we have $F\ge P_x(v):=z-v+2zv(1+x-v)(z+xv)$.
For $x\le v\le1$, we have
$P_x''(v)=4z[x^2+2x-1-3xv]\le4z[-2x^2+2x-1]\le0$.
Thus $P_x$ is concave and bounded below by the smaller of its endpoint
values. These are $P_x(1)=x(1-2x)\ge0$ and
$P_x(x)=1-4x^2+4x^3-2x^4\ge3/8$. The latter polynomial decreases
on $[0,1/2]$ because its derivative is $-4x(2-3x+2x^2)\le0$, and
its value at $x=1/2$ is $3/8$. Hence $F\ge0$, which implies
$D\ge0$ and $\partial C/\partial u\le0$.

The same argument with the two groups interchanged gives $\partial C/\partial v\le0$. Increasing $u,v$ preserves all lower-bound constraints used in this argument. We may consequently replace $u$ and $v$ by $e^{-s}$ and $e^{-t}$ to obtain a lower bound on $d_{\mathrm{pair}}$.

\paragraph{A balanced split.}
After that replacement put $E=e^{-z}$ and $c=ze^x\le1$. The inequality $c\le1$ follows from $\log(1-x)+x\le0$. Define $r(h)=(1-ce^{-h})/h$ for $h>0$. Because $A+B=1+x$, the replaced expression becomes $4d_{\mathrm{pair}}\ge J(A)+J(B)$, where $J(h)=(1+zE)r(h)+(1-zE)e^{h-1}r(h)$.

Both functions in this nonnegative combination are convex, as seen
from their integral representations
\begin{equation*}
 r(h)=\frac{1-c}{h}+c\int_0^1 e^{-th}\,dt,
 \qquad
 e^{h-1}r(h)=e^{-1}\left[\frac{1-c}{h}+\int_0^1 e^{th}\,dt\right].
\end{equation*}
Each right-hand side is a nonnegative combination of convex functions
of $h$. Jensen's inequality therefore gives
$d_{\mathrm{pair}}\ge\frac12J((1+x)/2)=g(x)$.
For the last equality, substituting $q_x=e^{-(1-x)/2}$ gives
$(1+x)g(x)=(1-zq_x)[1+q_x+zq_x^2-zq_x^3]$, which expands to the
expression in \cref{cert:owner-scalar}. That lemma yields
$d_{\mathrm{pair}}\ge M_0-c_0x$. Averaging over paired partitions
proves the desired inequality for $x\le1/2$. Zero group masses
follow by continuity, with retention probability $1$ at zero mass.

\paragraph{Large owner marginals.}
Suppose $x\ge1/2$, so $z=1-x\le1/2$. For a fixed owner group let $s$ be its other-player mass and put $u=x+s$. The opposite group's absence product is at least $1-(z-s)=u$. The owner's retention probability is at least $[1-ze^{-s}]/u$. Also $1+Q+(1-Q)Q_B\ge1+Q_B\ge1+u$. Thus this partition's conditional owner coefficient is at least $J_x(s)=(1+u)[1-ze^{-s}]/(2u)$.

Its derivative has the sign of $-1+ze^{-s}(1+u+u^2)$. The function $e^{-s}(1+u+u^2)$ is nondecreasing for $0\le s\le z$, since its derivative is $e^{-s}u(1-u)\ge0$. Therefore $ze^{-s}(1+u+u^2)\le3ze^{-z}\le3q/2<1$. Consequently $J_x$ is decreasing, and $J_x(s)\ge J_x(z)=1-ze^{-z}\ge1-q/2$.

Finally, $1-q/2-M_0=q[q^2(2-q)-1/2]>0$. Indeed $q>3/5$, and $q^2(2-q)$ increases on $[0,1]$ and is greater than $(3/5)^2(2-3/5)=63/125>1/2$. Thus every conditional coefficient is greater than $M_0$, which is stronger than $M_0-c_0x$ because $c_0>0$. This completes all cases.
\end{proof}

Since the actual partition is independent of the private supporting bases, multiplying Lemma~\ref{cert:owner-pointwise} by $\mathbb E w_{ij}$ and summing gives $D_{\mathrm{mod}}\ge M_0L-c_0G$. We combine this bound with the aggregate and covariance estimates in \cref{cert:diagonal-aggregate}.

\subsection{The Joint Bid Bound}

\begin{lemma}[Second-moment product bound]
\label[lemma]{cert:product}
If $x_i\in[0,1]$, $u=\sum_i x_i\le1$, and $V=\sum_i x_i^2$, then $\prod_i(1-x_i)\le e^{-u}(1-V/2)$.
\end{lemma}

\begin{proof}
The case $u=0$ is immediate, as is the case in which some $x_i=1$.
Otherwise Cauchy--Schwarz gives $\sum_i x_i^3\ge V^2/u\ge V^2$.
The logarithmic series and $0\le V\le1$ give
\begin{equation*}
 \sum_i\log(1-x_i)\le -u-\frac V2-\frac{V^2}{3},
 \qquad
 -\log(1-V/2)\le\frac V2+\frac{V^2}{8(1-V/2)}
 \le\frac V2+\frac{V^2}{4}.
\end{equation*}
It follows that $\sum_i\log(1-x_i)\le-u+\log(1-V/2)$.
Exponentiating proves the claim.
\end{proof}

We now apply \cref{cert:product} to the winning-bid
probabilities of $\Walg$ and $\Palg$.

For the vector $\mathbf a=(a_i)_i$, the winning-bid probabilities
before augmentation are $W_\tau=1-\mathcal P(\mathbf a)$ and
$P_\tau=1-\mathcal H(\mathbf a)+\mathcal H(y)-\mathcal H(y+\mathbf a)$.
The first difference in $P_\tau$ is the probability that a preferred
player bids above the threshold. The remaining difference is the
probability that no preferred player requests the item and at least
one secondary player bids above the threshold. The products follow
from independence across players.

We call $\mathbf a$ an active vertex if $a_i\in\{0,y_i\}$ for every $i$, and let $I=\{i:a_i=y_i\}$. At such a vertex, $s=\sum_{i\in I}y_i$, $G=\sum_{i\in I}y_i^2$, and $H=s(1-s)$.

\begin{lemma}
\label[lemma]{cert:joint-reserve}
Let $\Phi(s)=1-(1-s)e^{-s/2}/2-(1+s)e^{-s}/2$,
$h(s)=1-e^{-s}-as$, and
$\beta_P(s)=(1-s)e^{-s/2}/16+(1+s)e^{-s}/4$.
At every active vertex and for every $\kappa\ge0$,
\begin{equation*}
 P_\tau+\kappa W_\tau-(1+\kappa)as
 \ge\Phi(s)-as+\kappa h(s)
 +\left[\beta_P(s)+\frac{\kappa e^{-s}}2\right]G.
\end{equation*}
\end{lemma}

\begin{proof}
Put $p=\prod_{i\in I}(1-y_i/2)$, $r=\prod_{i\in I}(1-y_i)$, and $b=\prod_{i\notin I}(1-y_i/2)$. The product formula for $P_\tau$ is $1-p+b(p-r)$. Since $p\ge r$ and $b\ge1-\sum_{i\notin I}y_i/2=(1+s)/2$, it is at least $1-(1-s)p/2-(1+s)r/2$. Lemma~\ref{cert:product} gives $p\le e^{-s/2}(1-G/8)$ and $r\le e^{-s}(1-G/2)$. Substitution proves $P_\tau\ge\Phi(s)+\beta_P(s)G$. The same lemma gives $W_\tau\ge1-e^{-s}+(e^{-s}/2)G$.
\end{proof}

\begin{lemma}
\label[lemma]{cert:reserve-concavity}
For $0\le\kappa\le1/2$, the continuous extension of $Q_\kappa(s)=[\Phi(s)-as+\kappa h(s)]/[s(1-s)]$ is concave on $[0,1]$. Its endpoints are $Q_\kappa(0)=c_p+\kappa q^2$ and $Q_\kappa(1)=p_1+\kappa\delta$, where $c_p=3/4-a$ and $p_1=a-(q+q^2)/2$. Moreover, $\beta_P(s)\ge\beta+(q/16)(1-s)$ and $e^{-s}/2\ge\beta+\beta(1-s)$.
\end{lemma}

\begin{proof}
Let $v(s)=\Phi(s)-as+\kappa h(s)$. Then $v(0)=v(1)=0$ and $Q_\kappa(s)=-v[0,s,1]$, the negative second divided difference. The Hermite--Genocchi formula represents $v[0,s,1]$ as the integral of $v''(\alpha s+\eta)$ over the simplex $\alpha,\eta\ge0$, $\alpha+\eta\le1$. Differentiating twice under this integral shows that $Q_\kappa''(s)$ is the negative integral of $\alpha^2v^{(4)}(\alpha s+\eta)$.

For $s\in[0,1]$ and $0\le\kappa\le1/2$, we have
$(3-s-2\kappa)/2\ge1/2$ and $(9-s)e^{s/2}\le8\sqrt e$.
Differentiating $v$ four times therefore gives
\begin{equation*}
 v^{(4)}(s)=\frac{3-s-2\kappa}{2}e^{-s}
              -\frac{9-s}{32}e^{-s/2}
 \ge \frac{2-\sqrt e}{4}e^{-s}>0.
\end{equation*}
This proves concavity. The endpoint values follow from
$Q_\kappa(0)=v'(0)$ and $Q_\kappa(1)=-v'(1)$.

Finally, $-\beta_P'(s)=(3-s)e^{-s/2}/32+se^{-s}/4\ge q/16$, and $\beta_P(1)=\beta$. Integrating this inequality gives the first linear bound. The second is the tangent-line inequality for the convex function $e^{-s}/2$ at $s=1$.
\end{proof}

\subsection{Aggregate Diagonal Welfare}

Using the coefficient $d_i(y)$ from \cref{cert:owner-section}, we write $D_{\mathrm{mod},\tau}=\sum_i a_i d_i(y)$.

\begin{lemma}
\label[lemma]{cert:diagonal-aggregate}
Let $M(y)=\sum_i y_i d_i(y)$ and $V=\sum_i y_i^2$. Then $M(y)=1-2Q\mathcal H(y)+Q^2\ge M_0+m_0V$. Furthermore, $|d_i(y)-d_j(y)|\le1/4$ for every pair of owners. Consequently, $D_{\mathrm{mod},\tau}\ge sM(y)-H/4$.
\end{lemma}

\begin{proof}
For a fixed partition the total preferred modular coefficient, weighted by $y_i$, is $1-Q_A$. The corresponding secondary coefficient is $(1-Q_B)[Q+(1-Q)Q_A]$. Their sum simplifies to $1+Q^2-Q(Q_A+Q_B)$. Averaging and using $\mathbb E Q_A=\mathbb E Q_B=\mathcal H(y)$ proves the identity.

Lemma~\ref{cert:product} gives $Q\le q^2(1-V/2)$ and
$\mathcal H(y)\le q(1-V/8)$. The function $1-2uv+u^2$ decreases
in $v$ for $u\ge0$ and in $u$ for $u\le v$. Since
$q^2(1-V/2)\le q(1-V/8)$, we may replace $\mathcal H(y)$ first
and then $Q$ by their respective upper bounds. Expanding gives
\begin{equation*}
 M(y)\ge M_0+m_0V+\frac{q^3(2q-1)}8 V^2\ge M_0+m_0V.
\end{equation*}

For the covariance assertion, define $F(A)=r_A[1+Q+(1-Q)Q_{A^c}]$. We have $F(A)\le2$. Also $Q_{A^c}\ge1-u_{A^c}=u_A$, and $r_A\ge(1-e^{-u_A})/u_A$. Hence $F(A)\ge(1+u_A)(1-e^{-u_A})/u_A\ge1$, where the last inequality is equivalent to $e^{u_A}\ge1+u_A$; the case $u_A=0$ follows by continuity. Thus $1\le F(A)\le2$.

Fix distinct $i,j$ and sample a fair subset $T$ of the other players. Conditioning on whether the other distinguished owner joins the group gives $d_i-d_j=\frac14\mathbb E[F(T\cup\{i\})-F(T\cup\{j\})]$. The common term $F(T\cup\{i,j\})$ cancels. Therefore $|d_i-d_j|\le1/4$.

Finally, expanding $sM(y)$ and pairing the terms for $i$ and $j$ gives
\begin{equation*}
 D_{\mathrm{mod},\tau}-sM(y)
 =\sum_{i<j}(a_i y_j-a_j y_i)(d_i-d_j)
 \ge -\frac14\sum_{i<j}\bigl[a_i(y_j-a_j)+a_j(y_i-a_i)\bigr]
 =-\frac H4 .
\end{equation*}
The inequality uses $|d_i-d_j|\le1/4$ and
$|a_i y_j-a_j y_i|\le a_i(y_j-a_j)+a_j(y_i-a_i)$.
\end{proof}

The pointwise owner estimate in Lemma~\ref{cert:owner-pointwise} is $d_i(y)\ge M_0-c_0y_i$. Combining it with Lemma~\ref{cert:diagonal-aggregate} gives, at an active vertex, $D_{\mathrm{mod},\tau}-M_0s\ge-c_0G+\max\{0,(c_0+m_0s)G-H/4\}$. Here the aggregate bound uses $V\ge G$ and $H=s(1-s)$. The maximum must be introduced only after reducing the joint target to active vertices, as in \cref{sec:certificate}.

\subsection{Clipping Costs}

\begin{lemma}
\label[lemma]{cert:retention-envelope}
For group weights $x_i\in[0,1]$, let $u=\sum_i x_i$, $g=\sum_i x_i^2$, $r=[1-\prod_i(1-x_i)]/u$, and $d=u-g/u$ when $u>0$. With $\varphi(z)=(1-e^{-z})/z$ and $\varphi(0)=1$, we have $\varphi(u)\le r\le\varphi(d)$.
\end{lemma}

\begin{proof}
The lower bound follows from $\prod_i(1-x_i)\le e^{-u}$. For the upper bound, put $P(t)=\prod_i(1-tx_i)$ and $f(t)=-P'(t)/u$. Then $f(0)=1$, $f'(0)=-d$, and $r=\int_0^1f(t)\,dt$. All roots of $P$ are real and at least one; by Rolle's theorem the same is true of the roots of $P'$. Thus $\log f$ is concave on $[0,1)$, and its tangent at zero gives $f(t)\le e^{-dt}$. Integration proves the result. Zero coordinates and endpoint roots follow by continuity.
\end{proof}

Let $R=\varphi(2/5)=\frac52(1-e^{-2/5})$. Define the item-threshold clipping budget by $C_{R,\tau}=\sum_i a_i\mathbb E[(r_A-R)_+\mid i\in A]$. The actual modular clipping fee is $\frac12\sum_i a_i\mathbb E[(r_A-R)_+\{1+Q+(1-Q)Q_B\}\mid i\in A]$, which is at most this budget because the bracket is at most two. We use the same upper budget in the signed diagonal inequality and in the joint inequality in \cref{sec:certificate}.

\begin{lemma}
\label[lemma]{cert:mass-clip}
At an active vertex, the clipping budget satisfies
\begin{equation*}
 C_{R,\tau}\le(1-R)\left[\frac98G+B(s)\right],
 \qquad B(s)=
 \begin{cases}
 s-\dfrac98s^2, & 0\le s\le1/2,\\[2mm]
 \dfrac{(1-s)(5s+1)}8, & 1/2<s\le1.
 \end{cases}
\end{equation*}
\end{lemma}

\begin{proof}
Adding a player to a group cannot increase its fair retention. Indeed, adding weight $x$ to a group with mass $u$, product $Q$, and retention $r$ changes the retention to $(ur+xQ)/(u+x)\le r$, because $Q\le r$ follows from $Q\le e^{-u}\le1/(1+u)$. We may therefore delete all inactive players when upper-bounding clipping.

The function $\varphi$ is convex and decreasing, as is immediate from $\varphi(z)=\int_0^1e^{-tz}\,dt$. Its chord on $[0,2/5]$ and Lemma~\ref{cert:retention-envelope} imply $(r-R)_+\le(1-R)(1-\frac52d)_+$. For an active-only group of mass $U$, the parameter $d$ is the weighted average of $U-y_i$ with weights $y_i/U$. Convexity of the positive part therefore gives $U(r-R)_+\le(1-R)\sum_{i\text{ in group}}y_i(1-\frac52(U-y_i))_+$.

Let $U=\sum_{i\in I}y_i\xi_i$ with independent fair Bernoulli
variables $\xi_i$. Averaging over the two groups and flipping the
other players' Bernoulli variables conditional on $\xi_i=1$ gives
$C_{R,\tau}\le(1-R)J(s)$, where
$J(s)=2\mathbb E[U(1-\frac52(s-U))_+]$. This identity for the
positive parts requires no independence assumption about the
private bases. Since $U$ and $s-U$ have the same distribution,
$J(s)=\mathbb E[j_s(U)]$ with
$j_s(x)=x(1-\frac52(s-x))_++(s-x)(1-\frac52x)_+$.

The two cases in $B(s)$ give the same form of quadratic upper bound,
\begin{equation*}
 j_s(x)\le B(s)+\frac92\left(x-\frac s2\right)^2
 =\begin{cases}
 s-\dfrac92 x(s-x), & 0\le s\le1/2,\\[2mm]
 \dfrac{(2s+1)^2}{8}-\dfrac92 x(s-x), & 1/2<s\le1.
 \end{cases}
\end{equation*}

By symmetry we may assume $s/2\le x\le s$.
For $s\le1/2$, if both positive parts are nonzero, their weighted
sum is $s-5x(s-x)$. If only the term with weight $x$ is positive,
the difference between the upper bound and $j_s(x)$ is
$(s-x)(1-2x)\ge0$.

For $s>1/2$, when both terms are positive the difference is
$(2s-1)^2/8+x(s-x)/2\ge0$. When neither is positive, the upper
bound is at least $B(s)\ge0$. When only the term with weight $x$
is positive, the difference is $2[x-(2s+1)/4]^2\ge0$.
Since $\mathbb E U=s/2$ and $\operatorname{Var}(U)=G/4$,
taking expectations gives $J(s)\le B(s)+9G/8$, as required.
\end{proof}

\subsection{Scalar Bound and Numerical Checks}

For $\kappa=48/125$ and $t=(3/8)/(R^2+Rq^2)$, we use
$d(s)=c_0+m_0s$, $d_1=c_0+m_0$, and $T=t(1-R)$.
The coefficient of $G$ outside the positive part in \cref{sec:certificate} is
$\ell(s)=\beta_P(s)+\kappa e^{-s}/2-1/8-t[c_0+(9/8)(1-R)+Rq^2/4]$.
With $\ell_1=\ell(1)$ and $b_{\mathrm{lin}}=q/16+\kappa\beta$,
\cref{cert:reserve-concavity} gives $\ell(s)\ge\ell_1+b_{\mathrm{lin}}(1-s)$.

\begin{lemma}
\label[lemma]{cert:covariance-elimination}
Suppose $\ell_1<0$, $\ell_1+tc_0\ge0$, and
$d_1b_{\mathrm{lin}}+\ell_1(c_0+2m_0)\ge0$.
Then for $0\le s\le1$ and $G,H\ge0$,
\begin{equation*}
 \ell(s)G+t\max\{0,d(s)G-H/4\}\ge\frac{Hs\ell_1}{4d_1}.
\end{equation*}
\end{lemma}

\begin{proof}
If $\ell(s)\ge0$, the left-hand side is nonnegative and the claim
follows. Otherwise, $\ell(s)+td(s)\ge\ell_1+tc_0\ge0$. The
piecewise linear expression in $G$ attains its minimum at
$G=H/[4d(s)]$, with value $H\ell(s)/[4d(s)]$.
Replacing $\ell(s)$ by $L(s)=\ell_1+b_{\mathrm{lin}}(1-s)$ only
weakens this lower bound. Since $d(s)$ and $d_1$ are positive, the
remaining comparison follows from
\begin{equation*}
 d_1L(s)-s\ell_1d(s)
 =(1-s)\bigl[d_1b_{\mathrm{lin}}+\ell_1(c_0+m_0(1+s))\bigr]
 \ge(1-s)\bigl[d_1b_{\mathrm{lin}}+\ell_1(c_0+2m_0)\bigr]\ge0.
\end{equation*}
The first inequality uses $\ell_1<0$ and $s\le1$, and the second
is the last hypothesis.
\end{proof}

The reduction to a scalar inequality in \cref{sec:certificate} uses the two endpoint values in \eqref{eq:vertex-endpoints}.

\begin{lemma}[Numerical certificate]
\label[lemma]{cert:rational-check}
For the parameters in \eqref{eq:parameters}, we have $a<R<1$ and $b<a$,
and the hypotheses of \cref{cert:covariance-elimination} hold.
The endpoint values in \eqref{eq:vertex-endpoints} satisfy
$\min\{A_0,A_1\}>T(3-2\sqrt{2})/8$.
The ratio in \eqref{eq:rho} satisfies
$\rho=0.644432035\ldots>0.644432$.
\end{lemma}

\begin{proof}
The accompanying script \texttt{certificate.py} verifies these inequalities
using exact rational interval arithmetic. For $x\in\{1/2,2/5\}$, the
alternating-series bound places $e^{-x}$ between its Taylor sums of
degrees $61$ and $60$. An integer square root gives rational bounds
on $\sqrt{2}$.

The script checks that all denominators are positive and verifies
each strict inequality by bounding the difference away from zero.
For $\eta=T(3-2\sqrt2)/8$ and $\varepsilon=10^{-6}$,
\cref{tab:cert-margins} reports the relevant lower bounds,
rounded down to six decimal places. Both endpoint margins are
positive, and $\rho-\varepsilon>0.64443$ even after the sampling loss.
\end{proof}

\begin{table}[!ht]
\caption{Certified strict lower bounds for \cref{cert:rational-check}.
The endpoint margins are measured relative to $\eta=T(3-2\sqrt2)/8$.}
\label[table]{tab:cert-margins}
\centering
\begingroup
\renewcommand{\arraystretch}{1.12}
\begin{tabular}{@{}lr@{\hspace{2.8em}}lr@{}}
\toprule
Quantity & Lower bound & Quantity & Lower bound \\
\midrule
$R-a$                         & $0.192079$ & $1-R$               & $0.175800$ \\
$a-b$                         & $0.140864$ & $-\ell_1$           & $0.006349$ \\
$\ell_1+tc_0$                 & $0.025155$ & $d_1b_{\mathrm{lin}}+\ell_1(c_0+2m_0)$ & $0.022195$ \\
\addlinespace[2pt]
$A_0-\eta$                    & $0.003107$ & $A_1-\eta$          & $0.000100$ \\
$\rho$                        & $0.644432$ & $\rho-\varepsilon$  & $0.644431$ \\
\bottomrule
\end{tabular}
\endgroup
\end{table}

\end{document}